\documentclass[11pt]{article}

\usepackage[T1]{fontenc}
\usepackage{lmodern}
\usepackage[margin=1in]{geometry}
\usepackage{microtype}
\usepackage{xcolor}
\usepackage{amsmath}
\usepackage{amssymb}
\usepackage{bm}
\usepackage{graphicx}
\usepackage{booktabs}
\usepackage{array}
\usepackage{enumitem}
\usepackage[font=small,labelfont=bf]{caption}
\usepackage{hyperref}
\usepackage[nameinlink]{cleveref}

\setlist[enumerate]{leftmargin=.5in}
\setlist[itemize]{leftmargin=.5in}
\graphicspath{{figures/}}
\numberwithin{equation}{section}

\newcommand{\GP}{\mathcal{GP}}
\newcommand{\N}{\mathcal{N}}
\newcommand{\Kdisc}{\mathbf{K}_{\mathrm{disc}}}
\newcommand{\Rhat}{\widehat{R}}

\definecolor{linkblue}{rgb}{0.1,0.2,0.55}
\definecolor{citegreen}{rgb}{0.1,0.45,0.2}
\hypersetup{
  colorlinks=true, linkcolor=linkblue, citecolor=citegreen, urlcolor=linkblue,
  pdftitle={Hierarchical Bayesian Calibration of Low-Fidelity Models with Physics-Informed Gaussian Process Priors},
  pdfauthor={Michail Spitieris and Ingelin Steinsland}
}

\title{Hierarchical Bayesian Calibration of Low-Fidelity Models with\\
  Physics-Informed Gaussian Process Priors}
\author{Michail Spitieris\thanks{SINTEF, Trondheim, Norway (\href{mailto:michail.spitieris@sintef.no}{michail.spitieris@sintef.no}).}
\and Ingelin Steinsland\thanks{Department of Mathematical Sciences, Norwegian University of Science and Technology,
  Trondheim, Norway (\href{mailto:ingelin.steinsland@ntnu.no}{ingelin.steinsland@ntnu.no}).}}
\date{}
\makeatletter
\renewcommand*{\@fnsymbol}[1]{\@arabic{#1}}
\makeatother

\begin{document}

\maketitle

\begin{abstract}
Accounting for model discrepancy in Bayesian calibration can leave the physical parameters of scientific interest
weakly identified from observations of a single system. We propose a hierarchical Bayesian framework in which
information is shared across a population of related systems. Each individual is described by a low-fidelity physical
model and a Gaussian process (GP) discrepancy, where the physical model is either evaluated directly or encoded through
physics-informed GP priors. The individuals share information through population distributions for the physical
parameters and for the discrepancy covariance parameters, or, alternatively, through discrepancy covariance parameters
common to all individuals. Given the population parameters, the individuals are conditionally independent and the
likelihood factorizes over them. For large populations, we propose an amortized two-stage scheme, in which a
normalizing flow trained on simulated data proposes individual posteriors, the proposals are corrected by importance
sampling with the exact likelihood, and the corrected draws are used to approximate the population posterior. In the
simulation studies, hierarchical calibration reduces the individual 95\% credible interval widths by 31--70\% on
average, and the intervals still contain the true parameter values, while in the real data application the reduction
is approximately 60\%. For population sizes where Hamiltonian Monte Carlo (HMC) is
feasible, the amortized scheme gives posterior estimates of the physical parameters close to those of HMC, at a
substantially lower computational cost.


\end{abstract}

{\renewcommand{\thefootnote}{}\footnotetext{\textbf{Funding.} This work was supported by NTNU's Digital Transformation projects and the Research Council of Norway through the research project IMod, ``Partial differential equations, statistics and data: An interdisciplinary approach to data-based modelling'', project number 325114.}}

\section{Introduction}\label{sec:intro}

Physical models used in scientific inference simplify the processes they describe. When such a model is calibrated to
data without accounting for its structural error, the estimates of the physical parameters can be biased, and their
uncertainty too small to be credible~\cite{brynjarsdottir2014learning}. In their seminal work, Kennedy and
O'Hagan~\cite{kennedy2001bayesian} (KOH) added a model discrepancy term to account for the missing physics, a
formulation that has since been applied in many fields of science
\cite{bayarri2009predicting,arhonditsis2008bayesian,strong2012managing,spitieris2022bayesian}
and, as it is computationally expensive, has motivated a range of approximations
\cite{higdon2008computer,chang2015composite,gramacy2015local,chang2019computer,marmin2022deep}. Accounting for the
discrepancy has a cost of its own: since the discrepancy and the physical model together explain the data, they are
partly confounded, and the physical parameters are then only weakly informed, in particular when a single system is
observed sparsely and
with noise \cite{brynjarsdottir2014learning}. The question we address in this paper is where further information
about these parameters can come from.

The motivating application is the physical modeling of the cardiovascular system
\cite{westerhof2009arterial} in digital twin technologies \cite{DigitalTwinAdilogTrond,DigitalTwinScale}. The models
involved are low-fidelity models described by differential equations and are used to estimate physical parameters
that cannot be measured directly, such as arterial compliance $C$ and vascular resistance $R$. Digital twin
technologies are often intended to serve populations of individuals observed under similar measurement protocols,
with new individuals arriving over time \cite{DigitalTwinScale}. Although physical parameters and model discrepancies
vary across individuals, their population-level properties may be similar. Our working hypothesis is that sharing
information through a hierarchical Bayesian framework can reduce uncertainty in individual physical parameters while
accounting for model discrepancy.

Each individual is described by a low-fidelity physical model, either evaluated directly or encoded through
physics-informed Gaussian process (PIGP) priors
\cite{raissi2017machine,alvarez2013linear,pfortner2022physics,spitieris2022pipriors}, which encode the differential
equation of the low-fidelity model directly in the covariance, together with a GP discrepancy term for the missing
physics. An extra level in the hierarchy then lets both the physical
parameters and the discrepancy gain information from the other individuals. For the discrepancy we introduce two
pooling structures: one in which all individuals share the covariance parameters of their discrepancies, and one in
which those parameters have a population distribution of their own.

Sharing information between related tasks \cite{caruana1997multitask} is usually done with multi-task, or
multi-output, GP methods \cite{alvarez2012kernels,bonilla2007multi}. These couple the tasks through the covariance,
and for $M$ tasks with $n$ observations each the cost is $\mathcal{O}(M^3\cdot n^3)$ in general. Other multi-task
approaches instead share the kernel function across tasks \cite{lawrence2004learning,yu2005learning}, so that the
tasks are independent given the kernel. The proposed method belongs to this second category, since the
individuals are connected through the priors of their parameters rather than through the covariance.

A digital twin service must also scale to many individuals. Since the joint posterior of the hierarchical model gains
parameters with every individual, the cost of Hamiltonian Monte Carlo (HMC) per effective draw grows faster than the
number of individuals: for the
cardiovascular models of Section~\ref{sec:WK_sim} the wall time grows roughly as $M^{1.2}$ between 9 and 50
individuals, while the effective draws per minute fall by a factor of 8 to 22 (Appendix~\ref{app:hmc_scaling}).
Amortized simulation-based inference \cite{cranmer2020frontier} is a natural alternative: a neural network is trained
once on simulations from the model, and the posterior for new data then costs about one network evaluation, with
importance sampling under the exact likelihood available to correct it \cite{dax2023neural}. We bring this idea to
the hierarchy in two stages: each individual is fitted under a broad prior, and the population level is computed from
the individual draws. Two-stage schemes of this kind have been proposed before \cite{lunn2013fully,arruda2024amortized}.
Our scheme follows Arruda et al.~\cite{arruda2024amortized}, who estimate the marginal likelihood of the population
parameters from each individual's posterior draws, and adds a correction with the exact likelihood and an adaptive
focusing of the individual prior on the population.

\paragraph{Contributions} 1)~We extend discrepancy-aware calibration to a population of related physical systems,
where the individuals share information through population priors on their physical parameters. The individuals
remain conditionally independent given the global parameters, and therefore one likelihood evaluation costs
$\mathcal{O}(M\cdot n^3)$ for $M$ individuals with $n$ observations each, without approximations. 2)~We propose two
pooling structures for the covariance parameters of the individual discrepancies, one common to all individuals and
one with a population distribution, and we compare the two empirically in terms of the uncertainty of the physical
parameters and of the predictions. 3)~We propose a two-stage computational scheme for the hierarchy, combining
amortized proposals for the individuals, a correction with the exact likelihood and an adaptive focusing of the
individual prior, and we evaluate it against joint HMC on an adapted version of the hierarchical model.

The paper is organized as follows. Section~\ref{sec:background} reviews calibration with model discrepancy and
physics-informed priors for a single system, and Section~\ref{sec:method} presents the hierarchical calibration model,
its two pooling structures and its prior specification. Section~\ref{sec:computation} describes inference, both joint HMC and
the two-stage scheme. Section~\ref{sec:experiments} reports the numerical studies,
Section~\ref{sec:WK_real} the application to real cardiovascular data, and Section~\ref{sec:scalability} the
scalability and the
numerical accuracy of the two-stage scheme. Finally, Section~\ref{sec:discussion} concludes with a discussion.

\section{Calibration with model discrepancy and physics-informed priors}\label{sec:background}

In this section we review how model discrepancy and physics-informed priors are used to calibrate the physical model
of a single system. This is the background of the proposed method, and in Section~\ref{sec:method} we extend it to a
population of individuals.

\subsection{Accounting for model discrepancy}\label{sec:MD}

Let $\mathbf{x}=(x_1,\ldots,x_k)$ be the $k$ input variables, and $\bm{\phi}=(\phi_1,\ldots,\phi_p)$ the vector of
unknown parameters for the low-fidelity physical model $\eta(\mathbf{x},\bm{\phi})$. To account for the missing
physics of the low-fidelity model, KOH \cite{kennedy2001bayesian} proposed a Bayesian calibration framework that adds
a functional discrepancy term to the model. More specifically, the noise-corrupted observed
data $\mathbf{y}^{\mathcal{R}}$ are described by the physical model $\eta$ and the systematic model discrepancy
$\delta$
\begin{equation}\label{eq:KOH}
  y^{\mathcal{R}}(\mathbf{x}) = \eta(\mathbf{x},\bm{\phi}) + \delta(\mathbf{x}) + \varepsilon,
\end{equation}
where $\varepsilon$ is the noise term. Since the discrepancy is an unknown function of the inputs $\mathbf{x}$, KOH
used a flexible Gaussian process prior \cite{williams2006gaussian} to model the discrepancy,
$\delta(\mathbf{x})\sim\GP(0,K_\delta(\mathbf{x},\mathbf{x}'\mid\bm{\omega}))$. Running the physical model is usually
computationally expensive, and thus KOH replaced it with a GP emulator trained on $N$ simulator runs. This
results in a GP model which utilizes the two sources of information, $N$ simulator runs and $n$ observed data, and has
a computational complexity of $\mathcal{O}((N+n)^3)$, where typically $N\gg n$. If the physical model is fast to
evaluate, the computational complexity reduces to $\mathcal{O}(n^3)$. If an i.i.d.\ Gaussian error term,
$\varepsilon\sim N(0,\sigma^2)$, is assumed, independent of $\delta$, then for the vector
$\mathbf{y}^{\mathcal{R}}$ of observations at a finite set of inputs $\mathbf{X}$ we get the following model
formulation \cite{higdon2004combining}
\begin{equation}\label{eq:higdon}
  \mathbf{y}^{\mathcal{R}} \sim \N\big(\eta(\mathbf{X},\bm{\phi}),\,K_\delta(\mathbf{X},\mathbf{X}\mid\bm{\omega})+\sigma^2 I\big),
\end{equation}
where $I$ is the identity matrix, and this formulation will be used in Section~\ref{sec:toy}. We assign priors to
$(\bm{\omega},\bm{\phi},\sigma)$, in particular priors for $\bm{\phi}$ that reflect domain knowledge, and sample the
posterior with MCMC.

\subsection{Physics-informed Gaussian process (PIGP) priors}\label{sec:PIP}

We focus on the construction of PIGP priors for physical models that are described by linear differential equations
$\mathcal{L}^{\bm{\phi}}_x u(x)=f(x)$, where $\mathcal{L}$ is the linear differential operator and $\bm{\phi}$ the
vector of physical parameters. To simplify the notation we take $x$ to be univariate; however, the construction
extends directly to multivariate inputs (see, e.g., the examples in
\cite{raissi2017machine,spitieris2022pipriors}).

Suppose we have observations of the functions $u$ and $f$ at potentially different locations
$x_{u1},\ldots,x_{un_u}$ and $x_{f1},\ldots,x_{fn_f}$, where $n_u$ and $n_f$ are the number of data for the functions
$u$ and $f$, respectively. The corresponding observed data are $\mathbf{y}_u=(y_{u1},\ldots,y_{un_u})$ and
$\mathbf{y}_f=(y_{f1},\ldots,y_{fn_f})$. Raissi et al.~\cite{raissi2017machine} build physics-informed priors for
$\mathcal{L}^{\bm{\phi}}_x u(x)=f(x)$ by assuming at this step a zero-mean GP prior on $u(x)$, whose kernel
$K_{uu}$ has the derivatives that $\mathcal{L}^{\bm{\phi}}_x$ requires. Since $\mathcal{L}$ is linear, $f$ is then
also a GP, $f(x)\sim\GP(0,K_{ff}(x,x'\mid\bm{\theta},\bm{\phi}))$, where
$K_{ff}(x,x'\mid\bm{\theta},\bm{\phi})=\mathcal{L}^{\bm{\phi}}_x\mathcal{L}^{\bm{\phi}}_{x'}K_{uu}(x,x'\mid\bm{\theta})$,
and also $K_{uf}(x,x'\mid\bm{\theta},\bm{\phi})=\mathcal{L}^{\bm{\phi}}_{x'}K_{uu}(x,x'\mid\bm{\theta})$ and
$K_{fu}(x,x'\mid\bm{\theta},\bm{\phi})=\mathcal{L}^{\bm{\phi}}_{x}K_{uu}(x,x'\mid\bm{\theta})$. This results in a
multi-output (of $u$ and $f$) GP model that satisfies the differential equation. The physical parameters $\bm{\phi}$
have become hyperparameters of the physics-informed covariance matrix, and therefore standard tools for inference can
be used.

In earlier work \cite{spitieris2022pipriors}, we extended this approach to a Bayesian framework that also accounts
for model discrepancy in a model formulation similar to \eqref{eq:KOH}. More specifically, for noise-corrupted data
$\mathbf{y}_u$ and $\mathbf{y}_f$, we add a discrepancy function to $u$, and we have the following model
formulation
\begin{align*}
  \mathbf{y}_u &= u(\mathbf{x}_u) + \delta_u(\mathbf{x}_u) + \bm{\varepsilon}_u,\\
  \mathbf{y}_f &= f(\mathbf{x}_f) + \bm{\varepsilon}_f,
\end{align*}
where $\delta_u(x)\sim\GP(0,K_\delta(x,x'\mid\bm{\omega}))$ and $\varepsilon_u\sim N(0,\sigma_u^2)$,
$\varepsilon_f\sim N(0,\sigma_f^2)$ are the error terms. The latent field $u$, the discrepancy $\delta_u$ and the
two error terms are assumed mutually independent, which is what makes the covariance of \eqref{eq:PI} the sum of
the physics-informed, the discrepancy and the noise contributions. By assuming that
$u(x)\sim\GP(\mu_u(x_u\mid\bm{\beta}),K_{uu}(x,x'\mid\bm{\theta}))$, where $\mu_u$ is a mean function with parameters
$\bm{\beta}$, and consequently $\mu_f(x_f\mid\bm{\beta},\bm{\phi})=\mathcal{L}^{\bm{\phi}}_x\mu_u(x_u\mid\bm{\beta})$,
we get the following multi-output GP that accounts for model discrepancy
\begin{equation}\label{eq:PI}
  p(\mathbf{y}\mid\bm{\beta},\bm{\theta},\bm{\omega},\bm{\phi},\sigma_u,\sigma_f)
  = \N\big(\bm{\mu},\,\Kdisc+\mathbf{S}\big),
\end{equation}
where
\[
  \mathbf{y}=\begin{bmatrix}\mathbf{y}_u\\ \mathbf{y}_f\end{bmatrix},\quad
  \Kdisc=\begin{bmatrix}K_{uu}+K_\delta & K_{uf}\\ K_{fu} & K_{ff}\end{bmatrix},\quad
  \mathbf{S}=\begin{bmatrix}\sigma_u^2 I_u & 0\\ 0 & \sigma_f^2 I_f\end{bmatrix}
  \quad\text{and}\quad
  \bm{\mu}=\begin{bmatrix}\bm{\mu}_u(\mathbf{X}_u\mid\bm{\beta})\\ \bm{\mu}_f(\mathbf{X}_f\mid\bm{\beta},\bm{\phi})\end{bmatrix}.
\]
The posterior of all parameters, including $\bm{\phi}$, is sampled with HMC \cite{neal2011mcmc}. For the rest
of the paper we denote $\mathbf{X}=(\mathbf{X}_u,\mathbf{X}_f)$, where $\mathbf{X}$ can be multivariate, and
\eqref{eq:PI} can be written as
$p(\mathbf{y}\mid\bm{\beta},\bm{\theta},\bm{\omega},\bm{\phi},\sigma_u,\sigma_f)
=\N\big(\bm{\mu}(\mathbf{X}\mid\bm{\beta},\bm{\phi}),\,\Kdisc(\mathbf{X},\mathbf{X}\mid\bm{\theta},\bm{\omega},\bm{\phi})+\mathbf{S}\big)$.

\section{Hierarchical calibration}\label{sec:method}

We now extend the model of Section~\ref{sec:background} to a population of individuals, which is the main
contribution of this paper. We introduce the hierarchical model with its two pooling structures for the discrepancy,
and then we specify the priors.

\subsection{Hierarchical discrepancy hyperparameters}\label{sec:shared}

We now introduce the model for sharing information between individuals about the parameters of the physical model
and about the discrepancy; inference is treated in Section~\ref{sec:computation}. We assume that we have data from
$M$ individuals, where $m\in\{1,\ldots,M\}$ denotes the individual id, and $\mathbf{X}_m$ and $\mathbf{y}_m$ the
corresponding matrix of observed input data and vector of outputs for individual $m$. Note that in the case of
physics-informed priors, $\mathbf{X}_m$ and $\mathbf{y}_m$ stack the inputs and observations of both $u$ and $f$, as
described in Section~\ref{sec:PIP}. Our aim is to infer the physical parameters for each individual, denoted
$\bm{\phi}_m$. A summary of the notation is given in Appendix~\ref{app:notation}.

\begin{figure}[t]
  \centering
  \includegraphics[width=\linewidth]{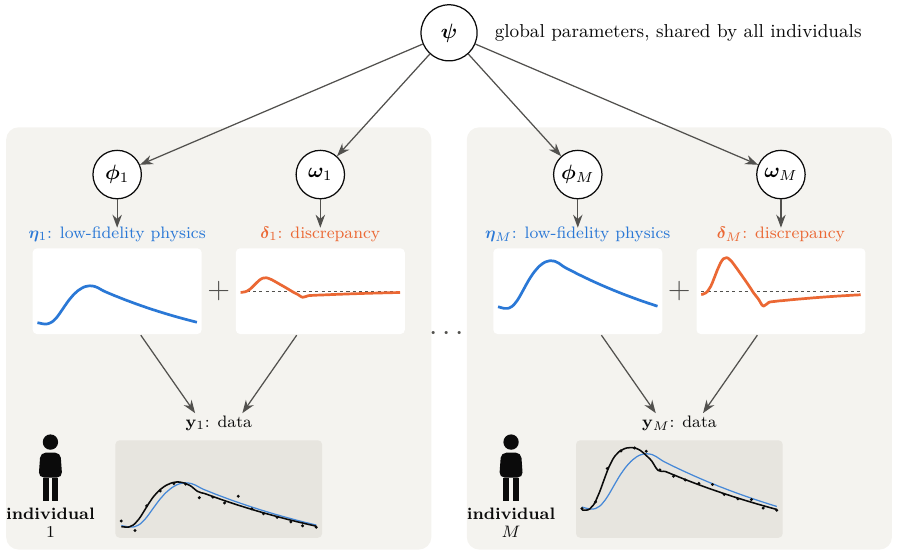}
  \caption{The hierarchical model of Section~\ref{sec:method}. The global parameters $\bm{\psi}$ are shared by all
  individuals. Individual $m$ has physical parameters $\bm{\phi}_m$ and discrepancy hyperparameters $\bm{\omega}_m$.
  Its latent field is the low-fidelity physical model $\bm{\eta}_m=\eta(\mathbf{X}_m,\bm{\phi}_m)$ (blue) plus a
  discrepancy $\bm{\delta}_m$ (orange), and its data $\mathbf{y}_m$ (grey panels) are their sum with noise. The curves
  come from the cardiovascular example of Section~\ref{sec:WK_sim}. Blue is the WK2 model fitted to a WK3 pressure
  waveform. Orange is the difference between WK3 and WK2; it is larger for individual $M$, whose $R_1$ is larger. Black
  is the WK3 pressure, with the noisy observations as dots. In the data panels, the thin blue line repeats the physics
  alone.}
  \label{fig:DAG}
\end{figure}

In our most general hierarchical model the individuals are linked through a population distribution for their
parameters. The latent field of individual $m$ consists of the physical model $\bm{\eta}_m$ and the discrepancy
$\bm{\delta}_m$, and we write $\mathbf{g}_m=\bm{\eta}_m+\bm{\delta}_m$ for their sum. The model is illustrated in
Figure~\ref{fig:DAG} and mathematically formulated below:
\begin{align}
  &\text{Individual likelihood:} && \mathbf{y}_m\mid\mathbf{g}_m \sim p(\mathbf{y}_m\mid\mathbf{g}_m) \label{eq:h1}\\
  &\text{Individual latent field:} && \mathbf{g}_m\mid\bm{\zeta}_m \sim \GP(\bm{\mu}_m,K_m\mid\bm{\zeta}_m) \label{eq:h2}\\
  &\text{Individual parameter priors:} && \bm{\zeta}_m\mid\bm{\psi} \sim p(\bm{\zeta}_m\mid\bm{\psi}) \label{eq:h3}\\
  &\text{Global parameters priors:} && \bm{\psi}\sim p(\bm{\psi}). \label{eq:h4}
\end{align}
We start by describing the model component for each individual $m$, illustrated for $m=1$ and $m=M$ in
Figure~\ref{fig:DAG}. Given the individual latent field $\mathbf{g}_m$, the observations are assumed
independent. Here $\GP(\cdot)$ with matrix arguments denotes a multivariate normal at the observed inputs. If the model is formulated as in \eqref{eq:higdon} we have
$\mathbf{g}_m\sim\GP(\eta(\mathbf{X}_m,\bm{\phi}_m),K_\delta(\mathbf{X}_m,\mathbf{X}_m\mid\bm{\omega}_m))$ with
$K_\delta$ and parameters as described in Section~\ref{sec:MD}. If the PIGP formulation in \eqref{eq:PI} is used we
have
$\mathbf{g}_m\sim\GP(\bm{\mu}(\mathbf{X}_m\mid\bm{\beta}_m,\bm{\phi}_m),\Kdisc(\mathbf{X}_m,\mathbf{X}_m\mid\bm{\theta}_m,\bm{\phi}_m,\bm{\omega}_m))$,
as described in Section~\ref{sec:PIP}.

The vector of all individual parameters for individual $m$ is denoted $\bm{\zeta}_m$. If the model is formulated as
in \eqref{eq:higdon}, the vector $\bm{\zeta}_m$ consists of the physical parameters $\bm{\phi}_m$ and the discrepancy
kernel hyperparameters $\bm{\omega}_m$, $\bm{\zeta}_m=(\bm{\phi}_m,\bm{\omega}_m)$. When the PIGP formulation in
\eqref{eq:PI} is used, the vector $\bm{\zeta}_m$ in addition includes the kernel and mean parameters
$(\bm{\theta}_m,\bm{\beta}_m)$, and consequently $\bm{\zeta}_m=(\bm{\phi}_m,\bm{\theta}_m,\bm{\beta}_m,\bm{\omega}_m)$.
The measurement-noise parameters are either specific to each individual or common to all individuals in the models of Section~\ref{sec:experiments} (Appendices~\ref{app:toy_priors}
and~\ref{app:wk_priors}); they are left out of $\bm{\zeta}_m$ and of the densities below to keep the notation
short. The individual parameters $\bm{\zeta}_m$ are conditionally independent given the global parameters
$\bm{\psi}$, and for $\bm{\psi}$ we use priors that reflect the population properties. Due to the conditional independence in the
hierarchical model, the joint density of the model decomposes as follows
\[
  p(\mathbf{y}_1,\ldots,\mathbf{y}_M,\mathbf{g}_1,\ldots,\mathbf{g}_M,\bm{\zeta}_1,\ldots,\bm{\zeta}_M,\bm{\psi})
  = p(\bm{\psi})\prod_{m=1}^{M}p(\mathbf{y}_m\mid\mathbf{g}_m)\,p(\mathbf{g}_m\mid\bm{\zeta}_m)\,p(\bm{\zeta}_m\mid\bm{\psi}).
\]
When the physical model is replaced by a GP emulator trained on $N$ simulator runs, as in KOH, the emulator is shared
by all individuals, which are then no longer conditionally independent given $\bm{\psi}$. Fitting the emulator to the
simulator runs alone \cite{bayarri2009modularization} restores the factorization, at the cost of an approximation; we
sketch this extension in Appendix~\ref{app:emulator}, but do not implement it.

\subsection{Common discrepancy hyperparameters}\label{sec:common}

When the discrepancy is expected to behave similarly across individuals, the discrepancy hyperparameters can be
shared. The $M$ discrepancies are then modeled as Gaussian processes with identical
hyperparameters. This corresponds to $\delta_m(\mathbf{X}_m)\sim\GP(0,K_\delta(\mathbf{X}_m,\mathbf{X}_m\mid\bm{\omega}))$,
with discrepancy hyperparameters $\bm{\omega}_m=\bm{\omega}$ that are identical for all the individuals. Note that
the discrepancies are not assumed to take (almost) the same values, but to be realizations from the same GP; for
example, the discrepancies have the same range and marginal variance. In this model, $\bm{\omega}$ therefore has a
fixed prior rather than a population distribution with global parameters. For example, if the
physical model is fast to evaluate, the input and the physical parameter are univariate, and we use the squared
exponential kernel of Section~\ref{sec:prior} for the discrepancy, we have that $\bm{\omega}=(\rho,\alpha)$, and the
joint density of Section~\ref{sec:shared} decomposes as follows
\[
  p(\mu_\phi)\,p(\tau_\phi)\,p(\rho)\,p(\alpha)\prod_{m=1}^{M}p(\mathbf{y}_m\mid\mathbf{g}_m)\,
  p(\mathbf{g}_m\mid\phi_m,\rho,\alpha)\,p(\phi_m\mid\mu_\phi,\tau_\phi),
\]
where $\mu_\phi$ and $\tau_\phi$ are the global parameters of the physical parameter (Section~\ref{sec:prior}), and
where the noise parameters and their priors are omitted.

\subsection{Prior specification}\label{sec:prior}

For simplicity, let us assume that the input $x$ and the physical parameter $\phi$ are both univariate and the
physical model $\eta(x,\phi)$ is fast to evaluate, so that it enters \eqref{eq:higdon} as the mean. The priors below
are a practical default, and they can be adapted to reflect specific domain knowledge.

For the physical parameter we use a population prior, which we write in the following non-centered parametrization
(see Section~\ref{sec:inference})
\begin{equation}\label{eq:prior_phi}
  \begin{split}
    \tilde{\nu}_{\phi,m} &\sim N(0,1),\\
    \phi_m &= \mu_\phi + \tau_\phi\cdot\tilde{\nu}_{\phi,m},
  \end{split}
\end{equation}
where the global parameters $\mu_\phi$ and $\tau_\phi$ are the location and the spread of the population, with priors
that reflect domain knowledge. When the physical parameter is positive, as the resistances and compliances of our
applications, we instead use $\tilde{\nu}_{\phi,m}\sim N^{+}(0,1)$, the standard normal distribution restricted to
$[0,\infty)$, so that $\mu_\phi$ is a lower limit learned from the population and $\phi_m\ge\mu_\phi$. In the case
studies we use $\mu_\phi\sim U(a_\mu,b_\mu)$ and $\tau_\phi\sim U(a_\tau,b_\tau)$, where the lower bound $a_\tau$ keeps
the population prior at least as wide as a plausible range of the parameter. Hence, the prior can be seen as a range
prior with a vague upper limit, rather than a prior that shrinks all individuals towards a common value, and as
Section~\ref{sec:scalability} shows, $a_\tau$ then also limits how much pooling can narrow the intervals of the
individuals (see also Appendix~\ref{app:atau}). The physical parameters are restricted to a plausible range, for example
$(0.5,3)$ for $R$ and $C$ in the individual models of the cardiovascular simulation study, and the values of all
priors are given in Appendices~\ref{app:toy_priors} and~\ref{app:wk_priors}.

The discrepancy is modeled with a GP prior $\delta(x)\sim\GP(0,K_\delta(x,x'\mid\bm{\omega}))$, where
$K_\delta(x,x')=\alpha^2\exp\!\big(-(x-x')^2/\rho^2\big)$ and $\bm{\omega}=(\alpha,\rho)$. For both parameters we use
log-normal population distributions, parametrized by the median and the log-scale spread, with the non-centered
parametrizations
\begin{equation}\label{eq:prior_rho}
  \tilde{\nu}_\rho \sim N(0,1),\qquad \rho = \exp\big(\log(m_\rho)+\tau_\rho\cdot\tilde{\nu}_\rho\big),
\end{equation}
and similarly
\begin{equation}\label{eq:prior_alpha}
  \tilde{\nu}_\alpha \sim N(0,1),\qquad \alpha = \exp\big(\log(m_\alpha)+\tau_\alpha\cdot\tilde{\nu}_\alpha\big),
\end{equation}
where the priors on the global parameters $m_\rho,\tau_\rho,m_\alpha,\tau_\alpha$ reflect the population-level
properties. With the PIGP prior, $\bm{\zeta}_m$ also contains the mean and kernel parameters $(\bm{\beta},\bm{\theta})$,
for which we use the same parametrizations as for $\phi$ and for the discrepancy, respectively.

The hierarchy provides additional information about the individual physical parameters through the assumed
population distributions. It does not, in general, eliminate the confounding between the physical model and the
discrepancy. The resulting posterior uncertainty depends on the appropriateness of the population model and on the
prior assumptions on the discrepancy. In particular, the lower bound $a_\tau$ holds the population spread above a
plausible range, so the prior should not be read as estimating the population heterogeneity freely when the
posterior of $\tau_\phi$ concentrates at that bound.

\section{Bayesian computation}\label{sec:computation}\label{sec:amortized}

We first describe joint sampling of the hierarchical posterior, and then the amortized two-stage scheme that makes
large populations practical.

\subsection{Joint sampling}\label{sec:inference}

Assume we have observations from $M$ individuals, $\mathbf{y}_{\mathrm{pop}}=(\mathbf{y}_1,\ldots,\mathbf{y}_M)$, and
the corresponding inputs are $\mathbf{X}_{\mathrm{pop}}=(\mathbf{X}_1,\ldots,\mathbf{X}_M)$. The posterior
distribution of the unknown parameters $\bm{\zeta}=(\bm{\zeta}_1,\ldots,\bm{\zeta}_M)$,
$\mathbf{g}=(\mathbf{g}_1,\ldots,\mathbf{g}_M)$ and $\bm{\psi}$ is given by
\begin{equation}\label{eq:post}
  p(\mathbf{g},\bm{\zeta},\bm{\psi}\mid\mathbf{y}_{\mathrm{pop}},\mathbf{X}_{\mathrm{pop}})
  \propto p(\bm{\psi})\prod_{m=1}^{M}p(\mathbf{y}_m\mid\mathbf{g}_m,\mathbf{X}_m)\,p(\mathbf{g}_m\mid\bm{\zeta}_m,\mathbf{X}_m)\,p(\bm{\zeta}_m\mid\bm{\psi}).
\end{equation}
In practice $\mathbf{g}_m$ is integrated out analytically, as in \eqref{eq:higdon} and \eqref{eq:PI}, and the sampler
targets $p(\bm{\zeta},\bm{\psi}\mid\mathbf{y}_{\mathrm{pop}},\mathbf{X}_{\mathrm{pop}})$, which is analytically
intractable, so that we rely on sampling methods. Since the dimension of the
posterior can be large, traditional MCMC methods, for example a Metropolis within Gibbs
implementation, can have slow mixing and fail to converge in practice. Hamiltonian Monte Carlo
\cite{neal2011mcmc,betancourt2017conceptual} provides an efficient alternative for sampling high-dimensional spaces.
Posteriors of hierarchical models often have a funnel-shaped geometry that is hard to sample, and the non-centered
parametrizations of Section~\ref{sec:prior} alleviate this \cite{betancourt2015hamiltonian}. We use the No-U-Turn
sampler (NUTS) \cite{hoffman2014no} as implemented in Stan \cite{carpenter2017stan}.

If we assume for simplicity that each of the $M$ individuals has $n$ observations, the computational complexity of
one likelihood evaluation is $\mathcal{O}(M\cdot n^3)$. The cubic complexity of the Gaussian process is manageable,
since $n$ is typically small (for large $n$, the scalable approximations of the PIGP priors in
\cite{spitieris2022pipriors} can be used), and the complexity increases just linearly with the number of individuals
$M$. However, the number of parameters also grows with $M$, and so does the work that HMC needs for each effective
draw.

For the cardiovascular models of Section~\ref{sec:WK_sim}, HMC takes about 2.5 minutes for 9 individuals and 19
minutes for 50 (Appendix~\ref{app:hmc_scaling}), and by extrapolation it would take hours for 500. For large
populations, we therefore propose the two-stage scheme of
Sections~\ref{sec:amortized_model}--\ref{sec:amortized_method}, which is evaluated on simulated data in
Section~\ref{sec:scalability}.

\subsection{Requirements of the two-stage scheme}\label{sec:amortized_model}

The two-stage scheme below applies to the hierarchical models of Section~\ref{sec:method} that satisfy two
conditions. First, the global parameters $\bm{\psi}$ must enter the model of each individual only through the prior
$p(\bm{\zeta}_m\mid\bm{\psi})$, as identity \eqref{eq:marginal} requires. A parameter shared by all individuals that
enters every likelihood $p(\mathbf{y}_m\mid\bm{\zeta}_m,\sigma)$ directly, for example a common noise level, would make
the stage-1 posteriors depend on it, and hence they could not be reused for different values of it. Such parameters
must therefore be individual parameters, either pooled through $\bm{\psi}$ or with their own priors. Note that the
individuals would remain conditionally independent given $\bm{\psi}$ and $\sigma$; it is the reuse of the stage-1
draws, not the independence, that a shared likelihood parameter breaks. Second, the prior $p_1$ of an individual
fitted alone must not depend on the data, since the flow is trained on simulations from it, and it must cover the
support of the population prior. In Section~\ref{sec:scalability} we adapt the hierarchical $\delta$ model of
Section~\ref{sec:WK_sim} accordingly.

\subsection{Two-stage inference}\label{sec:amortized_method}

Let $p_1(\bm{\zeta})$ denote the prior used when an individual is fitted alone in stage 1, which satisfies the second
requirement of Section~\ref{sec:amortized_model}. For the parameters that are not pooled it is the prior of the
individual model, and for the pooled ones it is a broad prior that covers the support of the population prior.

\paragraph{Stage 1: each individual under $p_1$}
First, a conditional normalizing flow $q(\bm{\zeta}\mid\mathbf{y})$ is trained once, by maximum likelihood on
$3\times10^7$ pairs $(\bm{\zeta},\mathbf{y})$ simulated from $p_1$ and the model. The flow is a neural spline flow
\cite{durkan2019neural} which is conditioned on a learned embedding of the data. Then, for individual $m$, draws from
$q(\bm{\zeta}\mid\mathbf{y}_m)$ are used as proposals for importance sampling with the exact likelihood, with weights
$p(\mathbf{y}_m\mid\bm{\zeta})\,p_1(\bm{\zeta})/q(\bm{\zeta}\mid\mathbf{y}_m)$. Therefore, the stage-1 draws target
the posterior $p_1(\bm{\zeta}\mid\mathbf{y}_m)$, and errors of the flow reduce the efficiency of the importance
sampler but, as long as the flow covers the posterior, not its accuracy as the number of draws grows
\cite{dax2023neural}. We use the Pareto $\hat{k}$ of the weights as a diagnostic
\cite{vehtari2024pareto}. If $\hat{k}>0.7$, we run rounds of adaptive importance sampling, in which the proposal is a
multivariate Student-$t$ fitted to the weighted draws and mixed with the flow. Individuals for which $\hat{k}$
remains above 0.7 are fitted with NUTS instead.

\paragraph{Stage 2: the population}
Given $S$ stage-1 draws $\bm{\zeta}_m^{(s)}$ from $p_1(\bm{\zeta}_m\mid\mathbf{y}_m)$, we have that
\begin{equation}\label{eq:marginal}
  \begin{split}
    p(\mathbf{y}_m\mid\bm{\psi}) &= \int p(\mathbf{y}_m\mid\bm{\zeta}_m)\,p(\bm{\zeta}_m\mid\bm{\psi})\,d\bm{\zeta}_m
    = p_1(\mathbf{y}_m)\,\mathbb{E}_{p_1(\bm{\zeta}_m\mid\mathbf{y}_m)}\!\left[\frac{p(\bm{\zeta}_m\mid\bm{\psi})}{p_1(\bm{\zeta}_m)}\right]\\
    &\approx p_1(\mathbf{y}_m)\,\hat{L}_m(\bm{\psi}),
    \qquad
    \hat{L}_m(\bm{\psi}) = \frac{1}{S}\sum_{s=1}^{S}\frac{p(\bm{\zeta}_m^{(s)}\mid\bm{\psi})}{p_1(\bm{\zeta}_m^{(s)})}.
  \end{split}
\end{equation}
Here $\bm{\zeta}_m^{(s)}$ are the resampled stage-1 draws of Appendix~\ref{app:amortized_settings}, so that the
average in \eqref{eq:marginal} is unweighted. Only the pooled components $\bm{\phi}_m$ and $\bm{\omega}_m$ enter
the ratio, because the other components have the same prior in both densities and cancel. Arruda et al.~\cite{arruda2024amortized} base their method on this
identity. In stage 2, we sample $\bm{\psi}$ from $p(\bm{\psi})\prod_m\hat{L}_m(\bm{\psi})$ by
random-walk Metropolis, which runs until the rank-normalized $\Rhat$ is at most 1.01 and the bulk and tail effective
sample sizes (ESS) are at least 400 \cite{vehtari2021rank}. Then, each individual is drawn from its stage-1 draws with
weights $p(\bm{\zeta}_m^{(s)}\mid\bm{\psi})/p_1(\bm{\zeta}_m^{(s)})$, and hence no likelihood is evaluated in stage 2.
Stage 2 is consistent as $S\to\infty$ but not exact for finite $S$. The effective number of stage-1 draws behind
each individual serves as a diagnostic. Note that the $\Rhat$ and the ESS of stage 2 are conditional on the finite
stage-1 sample: they assess the sampler, not the error in $\hat{L}_m$.

\paragraph{Focusing}
When the population is much narrower than $p_1$, only a few stage-1 draws fall where $p(\bm{\zeta}_m\mid\bm{\psi})$
has its mass, and therefore $\hat{L}_m(\bm{\psi})$ has high variance. For this reason, Arruda et al.~\cite{arruda2024amortized} recommend a
$p_1$ with a similar shape to the population. In our case the population is not known in advance, and hence the two
stages alternate in rounds. More specifically, after each stage 2, the stage-1 prior of the pooled components whose
population is narrow is narrowed around the current population, and both stages are run again. The flow is not
trained again when $p_1$ is narrowed; only the prior in the importance weights changes, and the proposal becomes a
Student-$t$ fitted to the previous draws and mixed with the flow. The number of rounds is fixed in advance rather than
set by a stopping rule.

\paragraph{The population prior}
The population prior is only used in stage 2. This means that it can be changed without training the flow again, as long
as $p_1$ covers its support, as also noted by Arruda et al.~\cite{arruda2024amortized}. On the other hand, methods that
also train a network for the population level \cite{rodrigues2021hnpe,habermann2025amortized} must be trained again
when the population model changes.

\subsection{Updating with new individuals}\label{sec:amortized_update}

The stored draws also allow the posterior to be updated when a new individual $M+1$ arrives with data
$\mathbf{y}_{M+1}$. Since
$p(\bm{\psi}\mid\mathbf{y}_{1:M+1})\propto p(\bm{\psi}\mid\mathbf{y}_{1:M})\,p(\mathbf{y}_{M+1}\mid\bm{\psi})$, the
new individual is fitted by stage 1 with the trained flow, and the stored $\bm{\psi}$ draws are reweighted by
$\hat{L}_{M+1}(\bm{\psi})$ from \eqref{eq:marginal}. This is one step of the iterated batch importance sampler of
Chopin~\cite{chopin2002sequential}, where the individuals take the place of the observations. When the effective
sample size of the weights falls below a threshold, the $\bm{\psi}$ draws are resampled and moved by a few steps of
the stage-2 sampler (resample--move; \cite{gilks2001following}). The existing individuals do not need a new stage 1,
since their stored stage-1 draws are reweighted as at the end of stage 2. Hence, an update costs one stage-1 fit and
occasionally a few moves of stage 2, and it targets the approximate population posterior defined by the estimates
$\hat{L}_m$.

The updating has two limitations. First, for a new individual outside the current population the weights
degenerate, and the update then relies on the moves or on a new stage 2; this case can be detected by the effective
sample size of the weights. Second, the flow can be reused only as long as the observation design stays the same.

\section{Numerical studies}\label{sec:experiments}

In this section and in Section~\ref{sec:WK_real} we compare the four models summarized in
Table~\ref{table:models} in three case studies. The first two models do not share individual information and are fitted for each of the $M$
individuals independently. The first model (individual, no $\delta$) does not account for model discrepancy, and
therefore it is the low-fidelity model with Gaussian noise, while the second model (individual) accounts for model
discrepancy and is given by \eqref{eq:higdon} or \eqref{eq:PI}. The third and the fourth model share information
between individuals through global parameters, as described in Section~\ref{sec:method}, and for the physical
parameters they both use the population prior \eqref{eq:prior_phi}. The third model (hierarchical, common $\delta$)
assumes common discrepancy hyperparameters for all individuals (Section~\ref{sec:common}), while the fourth model
(hierarchical $\delta$) uses a hierarchical prior for the discrepancy hyperparameters (Section~\ref{sec:shared}). The
priors of all models are given in Appendices~\ref{app:toy_priors} and~\ref{app:wk_priors}, and all models are fitted
with the No-U-Turn sampler in Stan, using three chains. The convergence diagnostics of every fit of the case studies and
of the appendices are reported in Appendix~\ref{app:diagnostics}. Each case study uses one simulated or observed
data set, and hence the numerical studies are controlled illustrations rather than repeated-sampling assessments.

\begin{table}[t]
  \centering
  \small
  \begin{tabular}{>{\raggedright\arraybackslash}p{0.21\linewidth}>{\raggedright\arraybackslash}p{0.22\linewidth}>{\raggedright\arraybackslash}p{0.19\linewidth}>{\raggedright\arraybackslash}p{0.26\linewidth}}
    \toprule
    model & physical parameters $\bm{\phi}_m$ & discrepancy $\bm{\delta}_m$ & discrepancy hyperparameters $\bm{\omega}_m$\\
    \midrule
    individual, no $\delta$ & separate for each individual & none & ---\\
    individual & separate for each individual & a GP for each individual & separate for each individual\\
    hierarchical, common $\delta$ & population prior \eqref{eq:prior_phi} & a GP for each individual & common to all individuals\\
    hierarchical $\delta$ & population prior \eqref{eq:prior_phi} & a GP for each individual & hierarchical prior \eqref{eq:prior_rho}--\eqref{eq:prior_alpha}\\
    \bottomrule
  \end{tabular}
  \caption{The four models that we compare in the case studies. In the WK models, the hierarchical models
  also share information about the kernel and mean parameters of the physics-informed prior
  (Appendix~\ref{app:wk_priors}).}
  \label{table:models}
\end{table}

\subsection{Toy example}\label{sec:toy}

We consider a conceptually simple model with one input variable $x$ and one physical parameter $\phi$. It is the pedagogic example of
Bayarri et al.~\cite{bayarri2007framework}, of which we generalize only the offset across individuals. The model
representing the reality $\mathcal{R}$ and the
misspecified model $\eta$ are the following exponential models
\begin{align*}
  y^{\mathcal{R}}(x) &= 3.5\cdot\exp(-\phi\cdot x)+b+\varepsilon,\\
  \eta(x,\phi) &= 5\cdot\exp(-\phi\cdot x),
\end{align*}
where $\varepsilon$ is a Gaussian noise term and $\eta$ is the solution of the first-order ODE
$d\eta/dx=-\phi\,\eta$ with $\eta(0)=5$. For noise-free
data and for a given value of the physical parameter, $\phi=\phi_0$, the discrepancy between the two models is
$-1.5\cdot\exp(-\phi_0\cdot x)+b$. However, in practice the discrepancy is an unknown function and we assume
$\delta(x)\sim\GP(0,K_\delta(x,x'))$.

\begin{figure}[t]
  \centering
  \includegraphics[width=\linewidth]{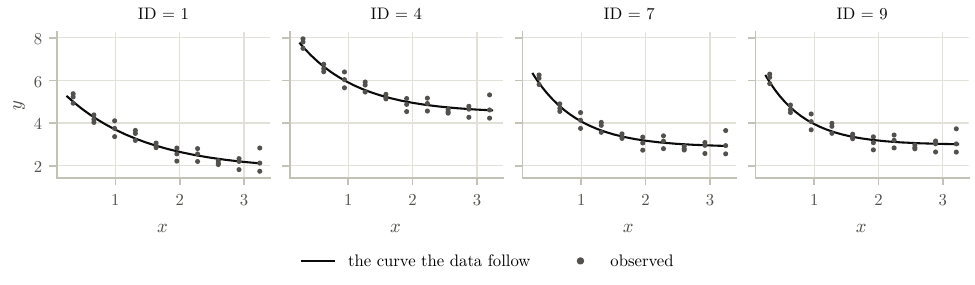}
  \caption{Toy example: simulated noisy data for four of the ten individuals in the data set, together with the curve
  that the data of each individual follow, $3.5\cdot\exp(-\phi_m(x-d_m))+b_m$.}
  \label{fig:toy_data}
\end{figure}

For the simulation study we assume there are $M=10$ individuals. For each individual, data are simulated according
to model $y^{\mathcal{R}}(x)$. The true physical parameter $\phi_m$ is set to be $0.7+0.1\cdot m$, and hence
$\phi_1=0.8$ and $\phi_{10}=1.7$. The individual offsets $b_m$ are drawn from $U(0.5,5)$. For all individuals
$\varepsilon\sim N(0,0.3^2)$. The data are simulated at ten equally spaced inputs
$x_j$ from 0.11 to 3.01, with three
replicates each, and individual $m$ is observed at the shifted inputs $x_j+d_m$, where $d_m\sim U(0.1,0.25)$. Hence,
at the inputs where it is observed, individual $m$ follows $3.5\cdot\exp(-\phi_m(x-d_m))+b_m$, and its discrepancy is
$(a_m-5)\cdot\exp(-\phi_m\cdot x)+b_m$ with $a_m=3.5\,e^{\phi_md_m}$. The shift $d_m$ thus makes
the discrepancy differ between individuals in shape as well as in level.
Figure~\ref{fig:toy_data} shows the simulated data and the underlying curves for four individuals.
Each model is fitted with three chains of 2,000 iterations, where the first 1,000 are warm-up, and the predictions in
Section~\ref{sec:pred_scores} are made at 20 equally spaced inputs in $[0.1,5]$.

\begin{figure}[t]
  \centering
  \includegraphics[width=\linewidth]{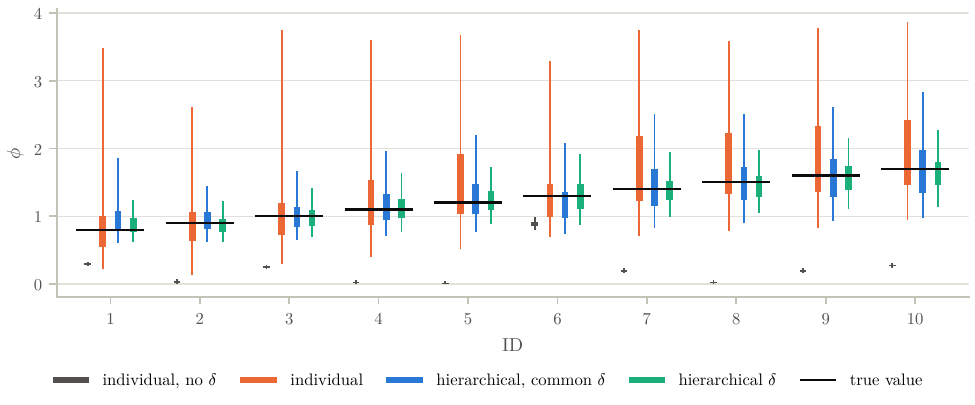}
  \caption{Toy example: 50\% (thick) and 95\% (thin) posterior credible intervals for the physical parameters. The
  black lines represent the true values of the parameter $\phi_m$ for each individual.}
  \label{fig:toy_CIs}
\end{figure}

In Figure~\ref{fig:toy_CIs}, we see the 50\% and 95\% credible intervals (CIs) of the physical parameter $\phi_m$ for
the four different model fits for each individual. If we do not account for model discrepancy
(individual, no $\delta$), the model produces biased and over-confident parameter estimates, which is in line with
Brynjarsd\'ottir and O'Hagan~\cite{brynjarsdottir2014learning}. The posterior CIs of the individual model that accounts for model discrepancy
cover the true values of the parameter. However, the intervals are wide, which might limit their use for
decisions. The posterior CIs of the models that share information (hierarchical, common
$\delta$ and hierarchical $\delta$) cover the true parameter values and they reduce the posterior uncertainties
substantially. For this data set, the model with individual discrepancy hyperparameters (hierarchical $\delta$) has
the smallest uncertainties. In Table~\ref{table:reduction}, we summarize the reduction of uncertainty of the proposed
method compared to the individual model that accounts for model discrepancy. The average relative reduction in the individual 95\% interval widths is 53\% for the model with common
discrepancy and 70\% for the model with hierarchical discrepancy. An experiment with 100 individuals of the same toy
model is given in Appendix~\ref{app:large}.

\begin{table}[t]
  \centering
  \begin{tabular}{llcc}
    \toprule
    case study & parameter & hierarchical, common $\delta$ & hierarchical $\delta$\\
    \midrule
    Toy example   & $\phi$ & 53 & 70\\
    \midrule
    WK simulation & $R$ & 33 & 31\\
                  & $C$ & 51 & 52\\
    \midrule
    WK real data  & $R$ & $-1$ & 1\\
                  & $C$ & 60 & 59\\
    \bottomrule
  \end{tabular}
  \caption{The average relative reduction in \% of the individual 95\% credible interval widths of the
  hierarchical models, relative to the individual model that accounts for discrepancy: $1-w/w_{\text{individual}}$ is
  computed for each individual and averaged over the individuals, where $w$ is the width of the 95\% credible
  interval. This is not the relative reduction of the mean width, which is what Section~\ref{sec:scalability}
  reports. Each case study uses one data set.}
  \label{table:reduction}
\end{table}

\subsection{Cardiovascular models: simulation study}\label{sec:WK_sim}

\begin{figure}[t]
  \centering
  \includegraphics{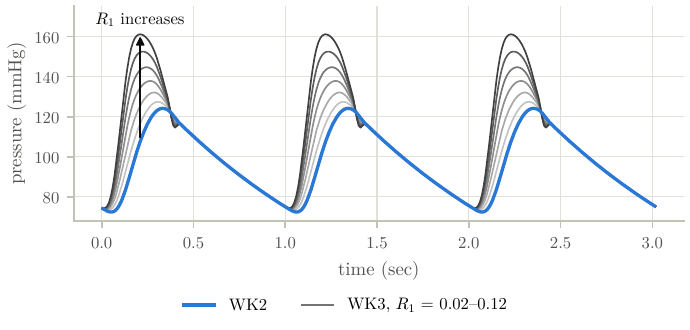}
  \caption{Blood pressure (three cardiac cycles/heartbeats) generated from the WK2 model (blue) and from the WK3 model
  for $R_1=0.02,0.04,\ldots,0.12$ (grey, darker for larger $R_1$). The flow and $C$ values are identical for both
  models, and $R_2$ of WK3 is equal to $R$ of WK2. In this case the WK3 pressure is equal to the WK2 pressure plus
  $R_1Q(t)$, and hence the amplitude of the WK3-generated curve increases linearly with $R_1$, while the models become
  equivalent for $R_1=0$.}
  \label{fig:WK23}
\end{figure}

The Windkessel (WK) models \cite{westerhof2009arterial} are linear differential equations that describe the
relationship between the blood pressure $P(t)$ and blood flow $Q(t)$ in terms of physically interpretable parameters.
The two-parameter WK model (WK2) is the basis for more complex models and is given by the following time-dependent
linear differential equation
\begin{equation}\label{eq:WK2}
  Q(t) = \frac{1}{R}P(t) + C\frac{dP(t)}{dt},
\end{equation}
where $R$ is the total vascular resistance and $C$ is the arterial compliance. These hemodynamic parameters are the
physical parameters of interest. The three-parameter WK model (WK3) is described by the differential equation
$\frac{dP(t)}{dt}+\frac{P(t)}{R_2C}=\frac{Q(t)}{C}\big(1+\frac{R_1}{R_2}\big)+R_1\frac{dQ(t)}{dt}$. The addition of the
third parameter $R_1$ can increase model flexibility and might fit the observed data better, although WK3 is known to
overestimate the total arterial compliance $C$ \cite{segers2008three}. In practice, $R_1$ controls the amplitude of
the blood pressure waveform (see Figure~\ref{fig:WK23}) and therefore controls the discrepancy between the two
models. The WK2 model is a special case of the WK3 when $R_1=0$, and also we have that
$R^{\mathrm{WK2}}=R_1^{\mathrm{WK3}}+R_2^{\mathrm{WK3}}$ \cite{westerhof2009arterial}. This relation defines the true
value of $R$ against which the WK2 estimates are compared in this section.

To validate the approach, we simulate data from a model that is more complex than the one we fit, but whose physical
parameters correspond to it in a known way: we fit WK2 ($\eta$ in Section~\ref{sec:MD}) to data simulated from WK3
($y^{\mathcal{R}}$ in Section~\ref{sec:MD}). We simulate data for $M=9$ individuals. For each individual
$m=1,2,\ldots,9$ we use an observed flow and given individual parameters $R_{1m}$, $R_{2m}$ and $C_m$ to simulate
pressure observations. The individuals take the nine combinations of $R_2\in\{1,1.15,1.3\}$ and
$C\in\{0.95,1.1,1.25\}$, and $R_{1m}$, which controls the discrepancy between WK2 and WK3, is drawn with replacement
from the grid $\{0.02,0.03,\ldots,0.10\}$. For the blood flow $Q(t)$, which is a measured inflow scaled by 0.95
and is the same for all individuals, we simulate the individual pressure $P_m(t)=\mathrm{WK3}(Q(t),R_{1m},R_{2m},C_m)$.
We add i.i.d.\ Gaussian noise to get flow and pressure observations as follows
\begin{align*}
  \mathbf{y}_{P_m} &= P_m(\mathbf{t}_P)+\bm{\varepsilon}_P, & \varepsilon_P&\sim N(0,4^2),\\
  \mathbf{y}_{Q_m} &= Q(\mathbf{t}_Q)+\bm{\varepsilon}_Q, & \varepsilon_Q&\sim N(0,10^2).
\end{align*}
For each individual we have 12 pressure and 14 flow observations per cardiac cycle, at the same time points for all
individuals, and two cycles, where the second cycle is a replicate at the same time points. Each model is fitted with three chains of
1,000 iterations, where the first 500 are warm-up.

Our modeling choice, the WK2 model \eqref{eq:WK2}, is a linear differential equation which can be written as
$\mathcal{L}^{\bm{\phi}}_t P(t)=Q(t)$, where $\mathcal{L}^{\bm{\phi}}_t=\frac{1}{R}+C\frac{d}{dt}$. By assuming that
$P(t)\sim\GP(\mu_P,K_{PP}(t,t'\mid\bm{\theta}))$, where
$K_{PP}(t,t')=\alpha_{\mathrm{WK2}}^2\exp\!\big(-(t-t')^2/\rho_{\mathrm{WK2}}^2\big)$, we construct a PIGP prior that
accounts for model discrepancy as described in Section~\ref{sec:PIP}, given by the formulation \eqref{eq:PI}, and we
compare the same four models as in Section~\ref{sec:toy}. For the models that account for discrepancy we assume that
$\delta_m(t_P)\sim\GP(0,K_{\delta_m}(t_P,t_P'))$, and we use the squared exponential kernel,
$K_\delta(t_P,t_P')=\alpha^2\exp\!\big(-(t_P-t_P')^2/\rho^2\big)$.

\begin{figure}[t]
  \centering
  \includegraphics[width=\linewidth]{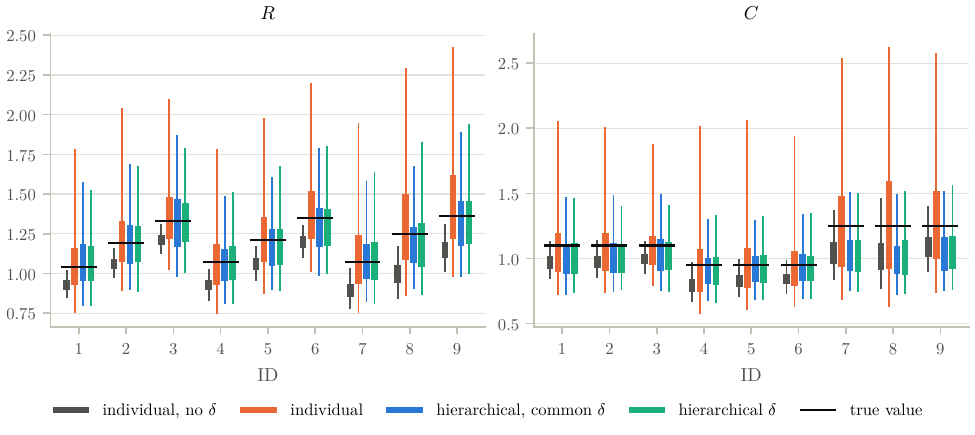}
  \caption{Cardiovascular simulation study: 50\% (thick) and 95\% (thin) credible intervals for the physical
  parameters based on the posterior distributions for the four different models for each individual. The black lines
  represent the true values, which for $R$ are equal to $R_{1m}+R_{2m}$.}
  \label{fig:wk_CIs}
\end{figure}

In Figure~\ref{fig:wk_CIs}, we see the 50\% and 95\% credible intervals for the posterior distributions of the
physical parameters $R_m$ and $C_m$, with the corresponding true values represented by black lines. The model which
does not account for model
discrepancy (individual, no $\delta$) systematically underestimates both physical parameters $R$ and $C$, which is in
line with Brynjarsd\'ottir and O'Hagan~\cite{brynjarsdottir2014learning} and the results for the toy example in Section~\ref{sec:toy}. For the $C$
parameter the true value is within the 95\% CI, though it is in the upper tail of the distribution. The individual
models that account for model discrepancy cover the true values for all individuals, though in some
cases the uncertainty is quite large. For example, for the individuals 7--9, which are the three with the largest
true $C$ of 1.25, the 95\% CIs of $C$ cover most of the prior range $U(0.5,3)$, and thus the result can have low
practical value. The models that share
information between individuals (hierarchical, common $\delta$ and hierarchical $\delta$) reduce the uncertainty
substantially and still cover the true parameter values. However, unlike in the toy example of
Section~\ref{sec:toy}, the model with hierarchical discrepancy hyperparameters has similar performance to the model
which assumes common discrepancy hyperparameters for all individuals. For this data set, this can be explained by the form of the
discrepancy. Although its amplitude grows with $R_{1m}$ (Figure~\ref{fig:WK23}), the discrepancy that is left after
fitting WK2 varies much less between individuals, and the posteriors of the population spreads $\tau_\rho$ and $\tau_\alpha$ have 95\%
intervals with lower endpoints close to zero. This is an interpretation supported by this data set rather than a
general property of the two models. The reduction of uncertainty of the proposed
approach is summarized in Table~\ref{table:reduction}: the average relative reduction in the individual 95\%
interval widths of $R$ and $C$ is 33\% and 51\% for the common discrepancy model and 31\% and 52\% for the
hierarchical discrepancy model. For this data set, therefore, individual discrepancy hyperparameters bring no benefit, and the more
parsimonious common $\delta$ model is sufficient. In Section~\ref{sec:pred_scores} we compare the
predictions of the models, and more details about the models, priors, predictions and implementation can be found in
Appendix~\ref{app:wk}.

\subsection{Prediction scores}\label{sec:pred_scores}

\begin{table}[t]
  \centering
  \small
  \begin{tabular}{llcccc}
    \toprule
    case study & score & \shortstack{individual,\\no $\delta$} & individual & \shortstack{hierarchical,\\common $\delta$} & \shortstack{hierarchical\\$\delta$}\\
    \midrule
    Toy example & RMSE & 0.783 & \textbf{0.075} & 0.089 & 0.084 \\
     & CRPS & 0.459 & 0.184 & 0.181 & \textbf{0.176} \\
     & NLPD & 1.265 & 0.356 & 0.304 & \textbf{0.255} \\
     & 50\% PI coverage & 0.55 & 0.60 & 0.55 & 0.49 \\
     & 95\% PI coverage & 0.89 & 0.97 & 0.96 & 0.95 \\
    \midrule
    WK simulation & RMSE & 7.42 & 2.41 & 2.37 & \textbf{2.36} \\
     & CRPS & 4.82 & 2.65 & \textbf{2.63} & \textbf{2.63} \\
     & NLPD & 3.56 & 2.99 & \textbf{2.96} & \textbf{2.96} \\
     & 50\% PI coverage & 0.59 & 0.54 & 0.50 & 0.50 \\
     & 95\% PI coverage & 0.98 & 0.98 & 0.95 & 0.95 \\
    \midrule
    WK real data & RMSE & 8.75 & 2.80 & 2.65 & \textbf{2.58} \\
     & CRPS & 4.93 & 1.53 & 1.48 & \textbf{1.44} \\
     & NLPD & 3.52 & 2.41 & 2.39 & \textbf{2.37} \\
     & 50\% PI coverage & 0.56 & 0.63 & 0.63 & 0.62 \\
     & 95\% PI coverage & 0.97 & 0.96 & 0.97 & 0.96 \\
    \bottomrule
  \end{tabular}
  \caption{Prediction scores, averaged over the individuals (lower RMSE, CRPS and NLPD are better, and the lowest
  value is in bold), and the coverage of the 50\% and 95\% prediction intervals. The output is $y$ for the toy example
  and the pressure for the WK case studies; Table~\ref{table:flow} in the appendix gives the scores for the flow.}
  \label{table:rmse}
\end{table}

In Table~\ref{table:rmse} we compare the predictions of the four models using the root mean square error (RMSE) of
the predictive mean, two proper scoring rules \cite{gneiting2007strictly}, namely the continuous ranked probability
score (CRPS) and the negative log predictive density (NLPD) under a normal approximation of the predictive
distribution, and the coverage of the central 50\% and 95\% prediction intervals, where the predictive distributions are computed as
in Appendix~\ref{app:pred}. Note that the predictions are not the main focus
of this paper, and that the reduction in the uncertainty of the physical parameters is not reflected in the
prediction uncertainty. This can be explained by the fact that the predictions depend on the sum of the physical model
and the discrepancy, which the data determine well even when the physical parameters are weakly identified, and
hence in the individual model the discrepancy compensates for the wider range of the physical parameters.

Accounting for model discrepancy has by far the largest effect on the predictive scores: for the model without
discrepancy, the CRPS is 1.8 to 3.4 times larger and the NLPD 0.6 to 1.2 nats higher. Among the models that account
for discrepancy, sharing information improves the predictive distributions only slightly, with a CRPS that is 1\% to
6\% lower, where in the real data the lower mean CRPS comes mainly
from one individual. However, the individual model has the lowest RMSE in the toy example (0.075 against 0.089 and
0.084). The 95\% prediction intervals contain 95--98\% of the new observations for pressure and for the toy example,
but only 82--89\% for flow in the simulation study (Table~\ref{table:flow}).

\section{Cardiovascular data application}\label{sec:WK_real}

In this case study we use blood pressure and blood flow data from a pilot randomized controlled trial which was
approved by REK Midt, the Regional Committee for Medical and Health Research Ethics of Central Norway, and
registered on ClinicalTrials.gov (NCT04151537). We have data for $M=8$
participants. For each individual we have 2 cycles of finger blood pressure ($n_P=24$) and aortic flow data
($n_Q=28$), where each cycle corresponds to the time between two consecutive heartbeats. The two signals
are measured at different sites, and hence the discrepancy also absorbs this difference.

We fit the same models as in Section~\ref{sec:WK_sim}, with the main difference that we use a periodic kernel since
the signals are periodic with the heartbeat. More specifically, we have that
$K_{PP}(t,t')=\alpha_{\mathrm{WK2}}^2\exp\!\big(-2\sin^2(\pi(t-t')/p)/\rho_{\mathrm{WK2}}^2\big)$ and for the
discrepancy kernel $K_\delta(t,t')=\alpha_\delta^2\exp\!\big(-2\sin^2(\pi(t-t')/p)/\rho_\delta^2\big)$. The heart
rate of each individual is known, hence we fix the period parameter $p$. Note that several priors differ from the
simulation study, for example the individual models allow $C$ up to 6 and the hierarchical models have noise levels
for each individual (see Appendix~\ref{app:wk_priors}). The sampler settings are the same as in
Section~\ref{sec:WK_sim}.

Table~\ref{table:reduction} gives the average relative reduction in the individual 95\% credible interval widths
of the models that share information, relative to the individual model that accounts for model discrepancy. For $C$ the reduction
is 60\% for the common $\delta$ model and 59\% for the hierarchical $\delta$ model. For $R$ there is practically no
reduction, and for the common $\delta$ model there is a small increase in interval width ($-1\%$). The reduction in
posterior interval width is substantially larger than the corresponding difference in marginal prior interval width:
the individual model uses $C\sim U(0.5,6)$, whose 95\% interval has width 5.2, while the population prior of $C$ has
a marginal 95\% interval of width 4.1 before any data are seen, which is only 22\% narrower. Since the true arterial
compliance and resistance are unknown, these results demonstrate increased posterior precision under the hierarchical
model rather than improved physiological accuracy.

We use the four models to predict the following cardiac cycle, which is held out from the fits. As in the
simulation study, the three models that account for model discrepancy predict much better than the model that does
not account for discrepancy. The models of the proposed method predict pressure slightly better than the individual
model that accounts for discrepancy (RMSE of 2.65 and 2.58 against 2.80; Section~\ref{sec:pred_scores}). More
information about the models, predictions and implementation can be found in Appendix~\ref{app:wk}.

\section{Scalability and numerical accuracy}\label{sec:scalability}

We now evaluate the two-stage scheme of Section~\ref{sec:computation} on simulated populations: how its cost grows
with the number of individuals, how closely it reproduces the posterior that HMC gives for the same model, and what
more individuals contribute to the estimates.

\begin{figure}[t]
  \centering
  \includegraphics[width=\linewidth]{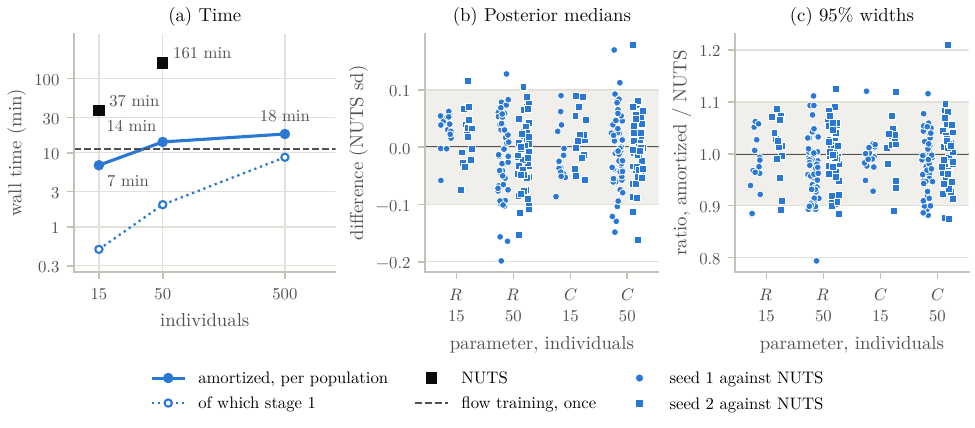}
  \caption{Amortized two-stage inference against NUTS on the same hierarchical WK2 model, for simulated populations of
  $M$ individuals. (a)~Wall time against $M$ for the reference run of Table~\ref{table:psi}, with stage~1 shown
  separately; the dashed line is the one-off training time of the flow. (b)~The difference between the amortized and
  NUTS posterior medians of $R$ and $C$ of each individual, in NUTS posterior standard deviations, for two further runs
  (circles and squares; Appendix~\ref{app:amortized_mc}). (c)~The ratio of the 95\% interval widths of each
  individual, amortized over NUTS, for the same two runs. The shaded bands mark $\pm0.1$~sd and $\pm10\%$.}
  \label{fig:amortized}
\end{figure}

\begin{figure}[!htbp]
  \centering
  \includegraphics[width=\linewidth]{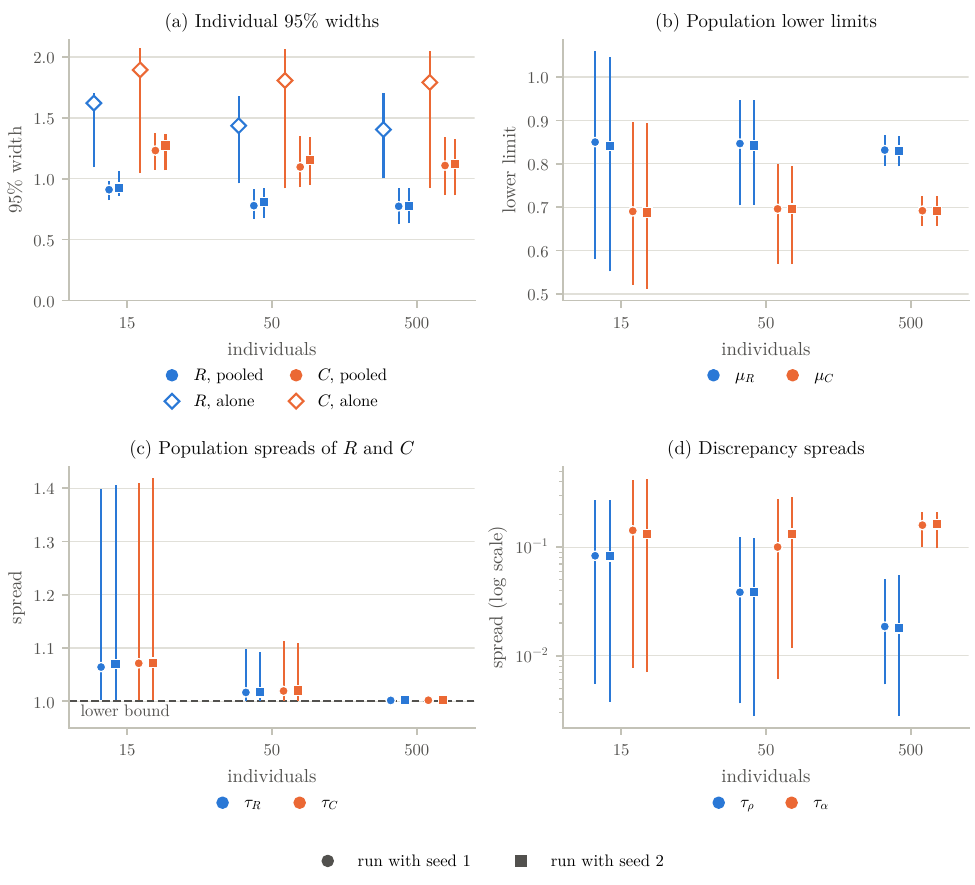}
  \caption{The amortized model as the population grows, in seeds 1 and 2 (circles and squares).
  (a)~The 95\% widths of $R$ and $C$ of the individuals, pooled (filled markers) and for each individual fitted alone
  with $R$ and $C$ uniform on $(0.5,3)$ (open diamonds), where the markers show the median across individuals and the
  bars the 10\% and 90\% quantiles. (b)~The population lower limits $\mu_R$ and $\mu_C$. (c)~The population spreads
  $\tau_R$ and $\tau_C$, with their lower bound of 1. (d)~The spreads $\tau_\rho$ and $\tau_\alpha$ of the discrepancy
  hyperparameters across individuals, on a log scale. Panels (b)--(d) show posterior medians and 95\% intervals.}
  \label{fig:population_size}
\end{figure}

\paragraph{Data}
We simulate populations of $M=15$, 50 and 500 individuals from WK3. The parameters are drawn uniformly over the
ranges of the grid in Section~\ref{sec:WK_sim}, and each individual has its own noise (see
Appendix~\ref{app:amortized_settings}). We use the hierarchical $\delta$ model of Section~\ref{sec:WK_sim}, adapted
to the requirements of Section~\ref{sec:amortized_model}: each individual has its own noise levels, the kernel and
mean parameters are not pooled, and the data-dependent prior $N(\bar{y}_{P,m},20^2)$ of the mean level is replaced by
$N(110,30^2)$, while under $p_1$ the range of $R$ and $C$ is widened to $(0.5,6)$, so that it covers the support of
the population prior (Appendix~\ref{app:amortized_priors}). Focusing narrows the stage-1 prior of $\log\rho_m$ and
$\log\alpha_m$ (Appendix~\ref{app:amortized_settings}), while $R$ and $C$ are not focused, since their population
prior is broad ($\tau\ge1$), and we use 3, 4 and 2 rounds for $M=15$, 50 and 500, respectively. We also run NUTS on the same model for $M=15$ and 50. The amortized scheme
is run three times with different seeds, which we call the reference run, reported in Table~\ref{table:psi} and
Figure~\ref{fig:amortized}a, and seeds 1 and 2, shown in Figures~\ref{fig:amortized}b--c
and~\ref{fig:population_size}.

\paragraph{Time}
On one GPU, the amortized fit takes 7, 14 and 18 minutes for $M=15$, 50 and 500, respectively, while the flow is
trained once in 11 minutes (Figure~\ref{fig:amortized}a and Table~\ref{table:times}). The time of stage 1 increases linearly with $M$ for each
focusing round, and it takes 0.5, 2 and 9 minutes in total, which is about half a second per individual and round.
The time of stage 2 is not proportional to $M$, since its length is determined by the convergence rule, and it takes
6 to 12 minutes. NUTS, with 1,000 warm-up and 1,000 sampling iterations for each of four chains in parallel on four
CPU cores, takes 37 and 161 minutes for $M=15$ and 50, and it is not run for $M=500$. These times are not comparable
with the 2.5 and 19 minutes of Section~\ref{sec:inference}, which are for the models of Section~\ref{sec:WK_sim},
with three chains of half the length and no per-individual $\bm{\theta}_m$, $\bm{\beta}_m$ or noise levels. The timings depend on the hardware and the implementation.

\paragraph{Agreement with NUTS}
For $M=15$ and 50, the amortized posterior medians of $R_m$, $C_m$, $\rho_m$ and $\alpha_m$ of each individual deviate
from those of NUTS by 0.03 to 0.07 NUTS standard deviations in median over the individuals, and by at most 0.19 for
any individual (Table~\ref{table:agreement}). Over the reference run and seeds 1 and 2
(Figure~\ref{fig:amortized}b), the medians of $R_m$ and $C_m$ of single individuals differ from those of NUTS by at
most 0.20 standard deviations. The 95\% widths agree within 2\% in median, and for every individual they are between
0.86 and 1.21 times those of NUTS, and between 0.79 and 1.21 times over the three runs (Figure~\ref{fig:amortized}c).
The population parameters agree within 0.13 NUTS standard deviations (Table~\ref{table:psi}). Focusing was important for obtaining accurate posterior approximations in this
experiment: without it, for $M=50$, the intervals of $\rho_m$ are 64\% too wide in median, the medians of
$\rho_m$ and $\alpha_m$ differ by up to one standard deviation, and single intervals of $R$ and $C$ are up to 36\% too
narrow or 30\% too wide (Table~\ref{table:agreement}).

We also find that most of the remaining differences are due to Monte Carlo error (Appendix~\ref{app:amortized_mc}).
More specifically, the two halves of the NUTS run give widths of single individuals between 0.84 and 1.16 times each
other, which is a similar spread as between the amortized fit and NUTS, and seeds 1 and 2
differ from each other as much as from NUTS. For $R$ and $C$, the estimated bias is below 0.02 NUTS standard
deviations for the medians and indistinguishable from zero for the widths. However, for the discrepancy hyperparameters, which are tightly
pooled, one of the three runs for $M=50$ placed the population means of $\log\rho$ and $\log\alpha$ 0.60 and 0.42 NUTS
standard deviations below NUTS, and this error is not detected by the $\Rhat$ and the ESS of stage 2.

\paragraph{The effect of more individuals}
Table~\ref{table:psi} gives the population parameters of the reference run for every size. In
Figure~\ref{fig:population_size} we follow seeds 1 and 2 from 15 to 500 individuals, and we compare
them with the case where each individual is fitted alone with $R$ and $C$ uniform on $(0.5,3)$, as in the individual
model. The population parameters are estimated more precisely as the population grows. The 95\% interval of the lower
limit $\mu_R$ becomes narrower, from about 0.49 for $M=15$ to 0.24 for 50 and 0.07 for 500, which is close to the
$1/\sqrt{M}$ rate, and $\mu_C$ behaves similarly. The spread of the discrepancy length scale across individuals is
reduced to about 0.01--0.02, so the length scale is almost common, while the spread of the amplitude is about 0.16,
which reflects the variation of $R_1$ across individuals (Section~\ref{sec:WK_sim}).

However, the individual intervals barely narrow beyond about 50 individuals. Pooling reduces the mean 95\% interval width of
$R$ by 37\%, 43\% and 44\% compared to the individual model for $M=15$, 50 and 500, and that of $C$ by 26\%, 32\%
and 32\%, while from 50 to 500 individuals the widths change by only 1--2\%. Note that this is the reduction of the
mean width, and not the average of the individual relative reductions that Table~\ref{table:reduction} reports. This is because the population
spreads $\tau_R$ and $\tau_C$ stay on their lower bound of 1 for every $M$. Therefore, even a perfectly known
population gives each individual a half-normal prior with scale 1 above $\mu$, and the remaining width is determined
by the data of the individual. The gain from pooling $R$ and $C$ is therefore bounded by the choice of $a_\tau$,
which encodes prior knowledge of the plausible range and is not learned from the data (Section~\ref{sec:prior}).
In Appendix~\ref{app:atau} we repeat the analyses with $a_\tau=0.1$, 0.25 and 0.5. The spreads stay on their lower
bound for every $a_\tau$, also for 500 individuals, and hence the likelihood of the low-fidelity model with a
discrepancy does not bound the spread from below. A smaller bound gives larger reductions, for example 41\% and 58\%
for $R$ and $C$ in the simulation study of Section~\ref{sec:WK_sim} for $a_\tau=0.5$, instead of 33\% and 51\%, and the
widths still stop decreasing after about 50 individuals, at a level that is set by $a_\tau$. However, for
$a_\tau\le0.25$ the 95\% intervals start to miss the physical values of $C$ in that simulation study, although they
still contain the best-fitting WK2 parameters, and for $a_\tau=0.1$ they also miss physical values in the populations
of this section.

With $a_\tau=1$, coverage does not change with $M$ (Table~\ref{table:coverage}): for every $M$, the 95\% intervals contain the physical values $R_1+R_2$ and $C$ of every
individual, as well as their best-fitting WK2 parameters, which are the parameters of the WK2 fit to the noise-free
WK3 pressure of the individual. For $M=500$ the 50\% intervals contain the physical values for 95--97\% of the
individuals. The intervals are conservative, as in Section~\ref{sec:experiments}, which follows from the same bound:
a half-normal prior with scale at least 1 is wide compared with the spread of the simulated parameters. This
inclusion is across the individuals of one simulated population, and hence it describes this design rather than
establishing nominal coverage across repeated data sets. Finally, the
two runs for $M=500$ agree on the population parameters within 0.17 posterior standard deviations. Their individual
medians differ by 0.07 standard deviations in median, as for 15 and 50 individuals, but by up to 0.54 for single
individuals (Appendix~\ref{app:amortized_mc}).

\begin{table}[!htbp]
  \centering
  \resizebox{\linewidth}{!}{%
  \begin{tabular}{lccccc}
    \toprule
    & NUTS, $M=15$ & amortized, $M=15$ & NUTS, $M=50$ & amortized, $M=50$ & amortized, $M=500$\\
    \midrule
    $\mu_R$          & 0.855 [0.565, 1.055] & 0.840 [0.556, 1.042] & 0.839 [0.696, 0.941] & 0.838 [0.697, 0.951] & 0.833 [0.792, 0.867]\\
    $\tau_R$         & 1.069 [1.003, 1.414] & 1.069 [1.003, 1.390] & 1.018 [1.001, 1.091] & 1.017 [1.001, 1.095] & 1.002 [1.000, 1.009]\\
    $\mu_C$          & 0.690 [0.517, 0.879] & 0.689 [0.517, 0.886] & 0.691 [0.554, 0.798] & 0.689 [0.565, 0.795] & 0.693 [0.655, 0.728]\\
    $\tau_C$         & 1.072 [1.002, 1.415] & 1.073 [1.003, 1.419] & 1.020 [1.001, 1.113] & 1.022 [1.001, 1.124] & 1.002 [1.000, 1.011]\\
    $\log m_\rho$    & $-1.728$ [$-1.893$, $-1.552$] & $-1.731$ [$-1.900$, $-1.556$] & $-1.792$ [$-1.873$, $-1.715$] & $-1.796$ [$-1.870$, $-1.715$] & $-1.807$ [$-1.819$, $-1.777$]\\
    $\tau_\rho$      & 0.082 [0.004, 0.265] & 0.088 [0.005, 0.273] & 0.035 [0.002, 0.119] & 0.034 [0.002, 0.124] & 0.012 [0.004, 0.052]\\
    $\log m_\alpha$  & 2.582 [2.341, 2.826] & 2.578 [2.353, 2.819] & 2.530 [2.410, 2.644] & 2.533 [2.411, 2.647] & 2.520 [2.483, 2.563]\\
    $\tau_\alpha$    & 0.135 [0.008, 0.419] & 0.136 [0.008, 0.410] & 0.107 [0.006, 0.274] & 0.105 [0.016, 0.275] & 0.157 [0.098, 0.208]\\
    \bottomrule
  \end{tabular}}
  \caption{Population parameters of the adapted hierarchical WK2 model of Section~\ref{sec:scalability}, from
  NUTS and from the amortized scheme: posterior median and 95\% interval. $m_\rho$ and $m_\alpha$
  are the population medians of the discrepancy length scale and marginal standard deviation.}
  \label{table:psi}
\end{table}

\section{Discussion}\label{sec:discussion}

We have presented a fully probabilistic hierarchical framework for learning individual physical parameters using
low-fidelity models while accounting for model discrepancy. In the case studies it reduces the individual 95\% credible interval
widths of the physical parameters by 31\% to 70\% on average in the simulation studies, and by about 60\% for the
arterial compliance in the real data, where the resistance is not better determined, while the intervals still
contain the true values. Its predictive distributions are broadly similar to those of fitting each individual
separately, with modest gains in CRPS and NLPD, although the individual model with discrepancy has the lowest RMSE in
the toy example (Section~\ref{sec:pred_scores}).
The cost of one likelihood evaluation increases linearly with the number of individuals, compared with a cost cubic
in $M$ for multi-output GP models that couple the tasks (without approximations). However, the cost of HMC per
effective draw grows faster (Appendix~\ref{app:hmc_scaling}). In cases where the individual data are large, scalable
GP approximations can be used (see, e.g., \cite{hensman2015mcmc,rossi2021sparse,spitieris2022pipriors}).

For populations of hundreds of individuals, joint HMC becomes the bottleneck. The amortized two-stage scheme of
Section~\ref{sec:computation} computes the hierarchical posterior of the adapted model of
Section~\ref{sec:scalability} from individual posteriors, which are proposed by a normalizing flow and corrected
with the exact likelihood. For simulated populations of 15 and 50 individuals it agreed with HMC on that model for
the physical parameters, while some discrepancy hyperparameters differed by more, and it fitted 500 simulated
individuals in about 18 minutes on one GPU, after 11 minutes of one-off training, with no HMC reference at that
size. More
individuals improve the estimates of the population parameters, but under the range prior the intervals of the
individuals do not become narrower beyond about 50 individuals, since the population spread stays at the bound that
is set by prior knowledge. The same stored draws would also allow the population to be updated as new individuals
arrive (Section~\ref{sec:amortized_update}), although this is not demonstrated here. A
full study, with calibration checks over the hyperprior, a reference for hundreds of individuals and real data, is
left for future work.

\paragraph{Limitations}
The precision of the individual physical parameters depends on the population model and on the priors. The gain from
pooling $R$ and $C$ is bounded by the lower bound $a_\tau$ of the population spread
(Section~\ref{sec:scalability}), where smaller bounds give larger reductions but intervals that start to miss the
physical values (Appendix~\ref{app:atau}), and the hierarchy narrows the posteriors without removing the confounding between
the physical model and the discrepancy (Section~\ref{sec:prior}). In the real data the
true arterial compliance and resistance are unknown, so the comparison shows increased posterior precision rather
than improved physiological accuracy.

The two-stage scheme has limitations of its own. First, stage 2 is consistent as the number of stage-1 draws increases, but
it is not exact, and it relies on enough stage-1 draws where the population has its mass, which is provided by
focusing (here at least 114 effective draws per individual). Second, the diagnostics of stage 2 do not detect the
Monte Carlo error of the stage-1 draws. For the discrepancy hyperparameters, which are tightly pooled, this error moved
the population mean of $\log\rho$ by 0.6 posterior standard deviations in one of three runs for $M=50$. Running two
seeds in parallel, for example on two GPUs at no extra wall time, can detect this error, while more stage-1 draws per
individual should reduce it. Third, the number of focusing rounds was fixed in advance, rather than set by a stopping
rule, and the flow is tied to one observation design. In addition, the comparison with NUTS stops at $M=50$, since NUTS for $M=500$ would take many hours, and for
$M=500$ we can only compare two runs of the two-stage scheme.

The population level could also be amortized. A network that maps the data of all individuals to a
proposal for $\bm{\psi}$ \cite{rodrigues2021hnpe,habermann2025amortized} could be reweighted against
$p(\bm{\psi})\prod_m\hat{L}_m(\bm{\psi})$. The population level would then also have its own $\hat{k}$, and this would
replace the random walk of stage 2.

Information sharing relies on the appropriateness of the assumed population model, and it may bias inference for
individuals that differ systematically from the population. In cardiovascular applications, such differences may
arise from age, health status or disease prevalence. A low effective sample size of the importance weights of an
individual (Section~\ref{sec:amortized_update}) indicates poor overlap with the current stage-1 sample or population
approximation, which is not by itself a reliable test for such individuals. Extending the population model to
incorporate relevant covariates is a natural direction for further work.

\paragraph{Code and data}
The code to reproduce every result, and the anonymized data of the trial, are available at
\url{https://github.com/MiSpitieris/hierarchical-calibration-low-fidelity-models}. The trial data may be used to reproduce and verify the results of the paper.

\bibliographystyle{siamplain}
\bibliography{refs}

\clearpage
\setcounter{section}{0}
\setcounter{figure}{0}
\setcounter{table}{0}
\setcounter{equation}{0}
\renewcommand{\thesection}{SM\arabic{section}}
\renewcommand{\thefigure}{SM\arabic{figure}}
\renewcommand{\thetable}{SM\arabic{table}}
\renewcommand{\theequation}{SM\arabic{section}.\arabic{equation}}
\crefname{section}{Appendix}{Appendices}
\Crefname{section}{Appendix}{Appendices}

\begin{center}
  {\Large\bfseries Supplementary Material}\\[0.5em]
  {\large Hierarchical Bayesian Calibration of Low-Fidelity Models with\\
  Physics-Informed Gaussian Process Priors}\\[0.5em]
  Michail Spitieris and Ingelin Steinsland
\end{center}
\bigskip

\section{Prediction equations}\label{app:pred}

We provide prediction equations for the two modeling cases discussed in the paper. The first case is when the
physical model $\eta(\mathbf{x},\bm{\phi})$ is fast to run (e.g., a fast numerical solver). The second case is when we
can use the physics-informed Gaussian process prior, and therefore no numerical discretization is needed.

\subsection{General case}\label{app:pred_general}

Standard GP prediction formulas can be used in this case, where the mean of the GP prior is the output of the physical
model $\eta(\mathbf{x},\bm{\phi})$ (\eqref{eq:higdon} in Section~\ref{sec:MD}). More specifically, for the observed
inputs $\mathbf{X}$, if $\mathbf{f}\sim\GP(\eta(\mathbf{X},\bm{\phi}),K(\mathbf{X},\mathbf{X}'))$, at new points
$\mathbf{X}_*$ the joint distribution of the noise corrupted data $\mathbf{y}=f(\mathbf{X})+\bm{\varepsilon}$,
$\bm{\varepsilon}\sim N(0,\sigma^2I)$, and $f(\mathbf{X}_*)=\mathbf{f}_*$ is
\begin{equation}
  \begin{bmatrix}\mathbf{y}\\ \mathbf{f}_*\end{bmatrix}\sim
  \N\left(\begin{bmatrix}\eta(\mathbf{X},\bm{\phi})\\ \eta(\mathbf{X}_*,\bm{\phi})\end{bmatrix},
  \begin{bmatrix}\mathbf{K}+\sigma^2I & \mathbf{K}_*\\ \mathbf{K}_*^{T} & \mathbf{K}_{**}\end{bmatrix}\right),
\end{equation}
where $\mathbf{K}=K(\mathbf{X},\mathbf{X})$, $\mathbf{K}_*=K(\mathbf{X},\mathbf{X}_*)$ and
$\mathbf{K}_{**}=K(\mathbf{X}_*,\mathbf{X}_*)$. The conditional distribution
$p(\mathbf{f}_*\mid\mathbf{X}_*,\mathbf{X},\mathbf{y})$ is also multivariate normal, and more specifically
\begin{equation}
  \begin{split}
    p(\mathbf{f}_*\mid\mathbf{X}_*,\mathbf{X},\mathbf{y}) &= \N(\bm{\mu}_*,\bm{\Sigma}_*),\\
    \text{where } \bm{\mu}_* &= \eta(\mathbf{X}_*,\bm{\phi})+\mathbf{K}_*^{T}(\mathbf{K}+\sigma^2I)^{-1}(\mathbf{y}-\eta(\mathbf{X},\bm{\phi})),\\
    \text{and } \bm{\Sigma}_* &= \mathbf{K}_{**}-\mathbf{K}_*^{T}(\mathbf{K}+\sigma^2I)^{-1}\mathbf{K}_*.
  \end{split}
\end{equation}

\subsection{Physics-informed Gaussian process case}\label{app:pred_pi}

We present the prediction equations for the models formulated with PIGP priors in Sections~\ref{sec:shared}
and~\ref{sec:common}. Suppose we want to predict both functional outputs, $u$ and $f$, at new inputs $\mathbf{X}_u^*$
and $\mathbf{X}_f^*$ respectively. Let $\mathbf{u}_*=u(\mathbf{X}_u^*)$ be the predictions for $u$. The conditional
distribution $p(\mathbf{u}_*\mid\mathbf{X}_u^*,\mathbf{X},\mathbf{y},\bm{\zeta})$ is multivariate Gaussian, and more
specifically
\begin{equation}
  \begin{split}
    p(\mathbf{u}_*\mid\mathbf{X}_u^*,\mathbf{X},\mathbf{y},\bm{\zeta}) &= \N(\bm{\mu}_u^*,\bm{\Sigma}_u^*),\\
    \bm{\mu}_u^* &= \mu_u(\mathbf{X}_u^*)+\mathbf{V}_u^{*T}(\Kdisc+\mathbf{S})^{-1}(\mathbf{y}-\bm{\mu}),\\
    \bm{\Sigma}_u^* &= K_{uu}(\mathbf{X}_u^*,\mathbf{X}_u^*)+K_\delta(\mathbf{X}_u^*,\mathbf{X}_u^*)-\mathbf{V}_u^{*T}(\Kdisc+\mathbf{S})^{-1}\mathbf{V}_u^*,
  \end{split}
\end{equation}
where
$\mathbf{V}_u^{*T}=\begin{bmatrix}K_{uu}(\mathbf{X}_u^*,\mathbf{X}_u)+K_\delta(\mathbf{X}_u^*,\mathbf{X}_u) & K_{uf}(\mathbf{X}_u^*,\mathbf{X}_f)\end{bmatrix}$.
These are the predictions of the bias-corrected output $u+\delta$. The conditional distribution
$p(\mathbf{f}_*\mid\mathbf{X}_f^*,\mathbf{X},\mathbf{y},\bm{\zeta})$ is multivariate Gaussian, and more specifically
\begin{equation}
  \begin{split}
    p(\mathbf{f}_*\mid\mathbf{X}_f^*,\mathbf{X},\mathbf{y},\bm{\zeta}) &= \N(\bm{\mu}_f^*,\bm{\Sigma}_f^*),\\
    \bm{\mu}_f^* &= \mu_f(\mathbf{X}_f^*)+\mathbf{V}_f^{*T}(\Kdisc+\mathbf{S})^{-1}(\mathbf{y}-\bm{\mu}),\\
    \bm{\Sigma}_f^* &= K_{ff}(\mathbf{X}_f^*,\mathbf{X}_f^*)-\mathbf{V}_f^{*T}(\Kdisc+\mathbf{S})^{-1}\mathbf{V}_f^*,
  \end{split}
\end{equation}
where $\mathbf{V}_f^{*T}=\begin{bmatrix}K_{fu}(\mathbf{X}_f^*,\mathbf{X}_u) & K_{ff}(\mathbf{X}_f^*,\mathbf{X}_f)\end{bmatrix}$.

\subsection{Extension to an emulated physical model}\label{app:emulator}

When the physical model $\eta(\mathbf{x},\bm{\phi})$ is expensive to run, KOH \cite{kennedy2001bayesian} replace it
by a GP emulator trained on $N$ simulator runs $\mathbf{z}=(z_1,\ldots,z_N)$ at the design points
$\mathbf{D}=\{(\mathbf{x}_j,\mathbf{t}_j)\}_{j=1}^{N}$, where $\mathbf{t}_j$ are the values of the physical parameters
used in run $j$. The emulator is
$\eta(\mathbf{x},\bm{\phi})\sim\GP\big(m_\eta(\mathbf{x},\bm{\phi}),K_\eta((\mathbf{x},\bm{\phi}),(\mathbf{x}',\bm{\phi}')\mid\bm{\theta}_\eta)\big)$,
and the same emulator enters the model of every individual. Hence the simulator runs and the data of all individuals
are jointly Gaussian, with
\begin{align*}
  \operatorname{Cov}(\mathbf{y}_m,\mathbf{y}_{m'}) &= K_\eta\big((\mathbf{X}_m,\bm{\phi}_m),(\mathbf{X}_{m'},\bm{\phi}_{m'})\big),
  \qquad m\neq m',\\
  \operatorname{Cov}(\mathbf{y}_m,\mathbf{y}_m) &= K_\eta\big((\mathbf{X}_m,\bm{\phi}_m),(\mathbf{X}_m,\bm{\phi}_m)\big)
  +K_\delta(\mathbf{X}_m,\mathbf{X}_m\mid\bm{\omega}_m)+\sigma^2I,\\
  \operatorname{Cov}(\mathbf{y}_m,\mathbf{z}) &= K_\eta\big((\mathbf{X}_m,\bm{\phi}_m),\mathbf{D}\big).
\end{align*}
The individuals are therefore no longer conditionally independent given $\bm{\psi}$. They are coupled through the
emulator, and also through $\bm{\theta}_\eta$, which enters every likelihood directly. One evaluation of the joint
likelihood costs $\mathcal{O}((N+Mn)^3)$, and the two-stage scheme of Section~\ref{sec:amortized_method} does not
apply, for the same reason as for a noise level shared by all individuals (Section~\ref{sec:amortized_model}).

Following Bayarri et al.~\cite{bayarri2009modularization}, the emulator can instead be fitted to the simulator runs
alone, with $\bm{\theta}_\eta$ fixed at an estimate $\hat{\bm{\theta}}_\eta$. Given $\mathbf{z}$, the emulator is then
a GP with mean $\mu^*$ and covariance $\Sigma^*$, given by the prediction equations of Appendix~\ref{app:pred_general}
with the simulator runs as data. If, in addition, the cross-covariances
$\Sigma^*\big((\mathbf{X}_m,\bm{\phi}_m),(\mathbf{X}_{m'},\bm{\phi}_{m'})\big)$, $m\neq m'$, are neglected, the model of
individual $m$ becomes
\begin{equation*}
  \mathbf{y}_m\mid\bm{\phi}_m,\bm{\omega}_m \sim
  \N\Big(\mu^*(\mathbf{X}_m,\bm{\phi}_m),\,\Sigma^*\big((\mathbf{X}_m,\bm{\phi}_m),(\mathbf{X}_m,\bm{\phi}_m)\big)
  +K_\delta(\mathbf{X}_m,\mathbf{X}_m\mid\bm{\omega}_m)+\sigma^2I\Big),
\end{equation*}
and the joint density factorizes over the individuals as in Section~\ref{sec:shared}. The emulator is factorized once,
at a cost of $\mathcal{O}(N^3)$, and one evaluation of the likelihood then costs $\mathcal{O}(M(N^2n+n^3))$, which is
linear in $M$. Neglecting the cross terms is an approximation. It is accurate when the predictive variance of the
emulator is small compared with the discrepancy and the noise, and there is no approximation when the emulator is
replaced by its predictive mean $\mu^*$, that is, when the emulator uncertainty is ignored. Since $\bm{\psi}$ then
enters the model of each individual only through $p(\bm{\zeta}_m\mid\bm{\psi})$, the two-stage scheme of
Section~\ref{sec:amortized_method} applies without change. Computationally cheaper emulators, for example local GP
approximations \cite{gramacy2015local} or deep GPs \cite{marmin2022deep}, enter only through $\mu^*$ and $\Sigma^*$. We
have not implemented this extension.

\section{Notation}\label{app:notation}

In Table~\ref{table:notation} we summarize the main symbols used in the article and in this
supplement, together with the section in which each is introduced.

\begin{table}[!ht]
  \centering
  \footnotesize
  \begin{tabular}{>{\raggedright\arraybackslash}p{0.25\linewidth}>{\raggedright\arraybackslash}p{0.47\linewidth}>{\raggedright\arraybackslash}p{0.18\linewidth}}
    \toprule
    symbol & meaning & introduced in\\
    \midrule
    $M$, $m$ & number of individuals; an individual & Section~\ref{sec:method}\\
    $n$ & number of observations of each individual & Section~\ref{sec:inference}\\
    $\mathbf{X}_m$, $\mathbf{y}_m$ & inputs and observations of individual $m$ & Section~\ref{sec:method}\\
    $\eta(\mathbf{x},\bm{\phi})$ & low-fidelity physical model & Section~\ref{sec:MD}\\
    $\bm{\phi}$, $\bm{\phi}_m$ & physical parameters (of individual $m$) & Sections~\ref{sec:MD}, \ref{sec:method}\\
    $\delta$, $\bm{\delta}_m$ & model discrepancy & Sections~\ref{sec:MD}, \ref{sec:shared}\\
    $K_\delta$, $\bm{\omega}=(\rho,\alpha)$ & discrepancy kernel; its length scale and marginal standard deviation & Sections~\ref{sec:MD}, \ref{sec:prior}\\
    $u$, $f$, $\mathcal{L}^{\bm{\phi}}_x$ & output and input of a linear differential equation $\mathcal{L}^{\bm{\phi}}_xu=f$ & Section~\ref{sec:PIP}\\
    $\bm{\theta}$, $\bm{\beta}$ & kernel and mean parameters of a PIGP prior & Section~\ref{sec:PIP}\\
    $\Kdisc$ & covariance of a PIGP prior with discrepancy & Section~\ref{sec:PIP}\\
    $\sigma_u$, $\sigma_f$; $\sigma_P$, $\sigma_Q$; $\sigma$ & noise standard deviations (of $u$ and $f$; of pressure and flow; in the toy example) & Sections~\ref{sec:PIP}, \ref{sec:experiments}\\
    $\bm{\zeta}_m$ & all parameters of individual $m$ & Section~\ref{sec:shared}\\
    $\mathbf{g}_m=\{\bm{\eta}_m,\bm{\delta}_m\}$ & latent field of individual $m$ & Section~\ref{sec:shared}\\
    $\bm{\psi}$ & global (population) parameters & Section~\ref{sec:shared}\\
    $\mu_\phi$, $\tau_\phi$ & location (lower limit, for a positive $\phi$) and spread of the population prior of $\phi$ & Section~\ref{sec:prior}\\
    $\tilde{\nu}$ & standardized parameter of a non-centered parametrization & Section~\ref{sec:prior}\\
    $m_\rho$, $\tau_\rho$; $m_\alpha$, $\tau_\alpha$ & population median and log-scale spread of $\rho$; of $\alpha$ & Section~\ref{sec:prior}\\
    $N^{+}(0,s)$ & half-normal distribution with scale $s$ & Section~\ref{sec:prior}\\
    $P(t)$, $Q(t)$ & blood pressure and blood flow & Section~\ref{sec:WK_sim}\\
    $R$, $C$ & resistance and compliance of WK2 & Section~\ref{sec:WK_sim}\\
    $R_1$, $R_2$ & resistances of WK3, with $R=R_1+R_2$ & Section~\ref{sec:WK_sim}\\
    $p_1(\bm{\zeta})$ & prior of one individual fitted alone (stage~1) & Section~\ref{sec:amortized_method}\\
    $q(\bm{\zeta}\mid\mathbf{y})$ & conditional normalizing flow & Section~\ref{sec:amortized_method}\\
    $S$, $\bm{\zeta}_m^{(s)}$ & number of stage-1 draws; the draws & Section~\ref{sec:amortized_method}\\
    $\hat{L}_m(\bm{\psi})$ & Monte Carlo estimate of $p(\mathbf{y}_m\mid\bm{\psi})/p_1(\mathbf{y}_m)$ & Section~\ref{sec:amortized_method}\\
    \bottomrule
  \end{tabular}
  \caption{The main symbols.}
  \label{table:notation}
\end{table}

\section{Toy example (Section~\ref{sec:toy})}\label{app:toy}

In this section, the priors and additional results for the toy example of Section~\ref{sec:toy} are presented.

\subsection{Priors}\label{app:toy_priors}

In Table~\ref{table:toy_priors} we give the priors of the four toy models. The individual models have their own
parameters for each individual, while the hierarchical models share $\sigma$, and the model with common discrepancy
also shares $\rho$ and $\alpha$. The discrepancy kernel is $K_\delta(x,x')=\alpha^2\exp\!\big(-(x-x')^2/\rho^2\big)$.
Here, $N(m,s)$ denotes the normal distribution with standard deviation $s$, restricted to the given interval where
there is one, $N^{+}(0,s)$ the half-normal distribution, $\text{IG}(a,b)$ the inverse gamma distribution with shape
$a$ and scale $b$, and ``flat'' an improper uniform prior.

\begin{table}[ht]
  \centering
  \footnotesize
  \setlength{\tabcolsep}{4pt}
  \begin{tabular}{>{\raggedright\arraybackslash}p{0.11\linewidth}>{\raggedright\arraybackslash}p{0.15\linewidth}>{\raggedright\arraybackslash}p{0.15\linewidth}>{\raggedright\arraybackslash}p{0.24\linewidth}>{\raggedright\arraybackslash}p{0.24\linewidth}}
    \toprule
    parameter & individual, no $\delta$ & individual & hierarchical, common $\delta$ & hierarchical $\delta$\\
    \midrule
    $\phi_m$ & $N(1,2)$ on $[0,5]$ & $N(1,2)$ on $[0,5]$ & $\mu+\tau\tilde{\nu}_m$, $\tilde{\nu}_m\sim N(0,1)$ on $[0,3]$; $\mu\sim U(0.5,1.8)$, $\tau\sim U(1,2)$ & the same\\
    $\sigma$ & $U(0,2)$ & $U(0,2)$ & flat on $(0,\infty)$, shared & flat on $(0,\infty)$, shared\\
    $\rho$ & --- & $U(0,6)$ & $U(0,6)$, common & log-normal: $m_\rho\sim\text{IG}(2,0.5)$, $\tau_\rho\sim N^{+}(0,0.5)$\\
    $\alpha$ & --- & $U(0,4)$ & $U(0,4)$, common & log-normal: $m_\alpha\sim N^{+}(0,2)$, $\tau_\alpha\sim N^{+}(0,0.5)$\\
    \bottomrule
  \end{tabular}
  \caption{Priors of the toy models (Section~\ref{sec:toy}, Appendix~\ref{app:large}).}
  \label{table:toy_priors}
\end{table}

\subsection{Posteriors for individual parameters}

\begin{figure}[ht]
  \centering
  \includegraphics[width=\linewidth]{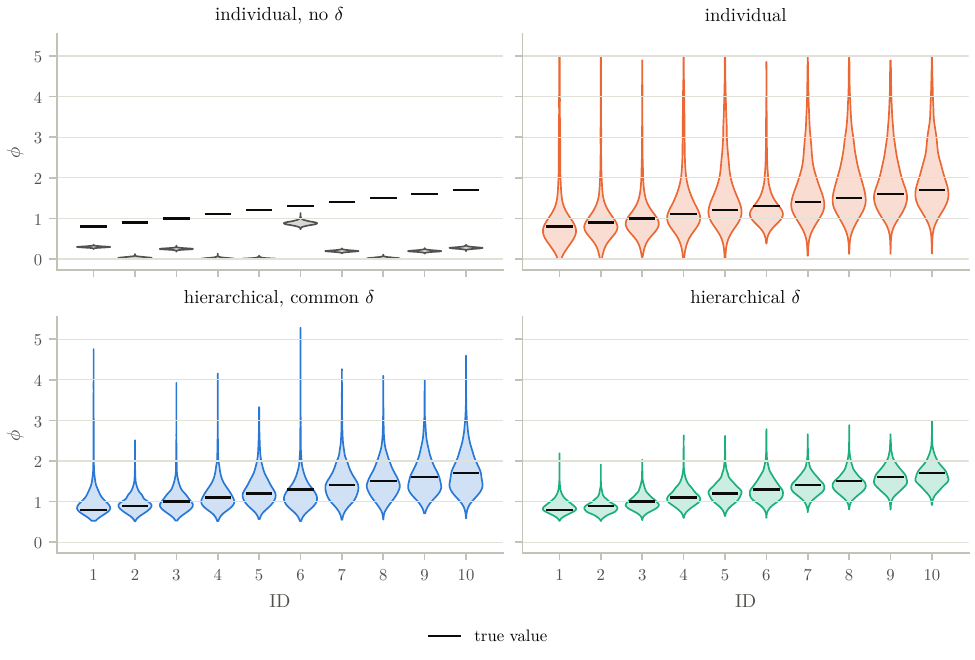}
  \caption{Toy example, posteriors: the posterior distributions of the physical parameter $\phi$ of each individual
  (ID) for the four models. The black lines represent the true values.}
  \label{fig:post_toy}
\end{figure}

In Figure~\ref{fig:post_toy}, we plot the posterior distributions for the physical parameter of interest $\phi$ for
all $M$ individuals (ID) and the four different approaches. First, we observe that if we do not account for model
discrepancy (individual, no $\delta$), the posterior distributions for all individuals are biased and do not cover
the true value. The other three models, which account for model discrepancy, cover the true value; however, the model
that does not share information (individual) has too large uncertainty. In contrast, the other two models share
information on the physical parameter with common discrepancy hyperparameters (hierarchical, common $\delta$) or with
a hierarchical prior on the discrepancy hyperparameters (hierarchical $\delta$), and they reduce the posterior
uncertainty. The latter is more flexible, allows for different discrepancies, and for this data set it has the
smallest uncertainty.

\subsection{Predictions}

We present the predictions obtained for all individuals as described in Appendix~\ref{app:pred}. In
Figure~\ref{fig:pred_toy}, we plot the predictions for all four approaches. We have two regions of predictions: on the
left of the vertical dotted line, where we have observed data (interpolation), and on the right, where we have not
observed data (extrapolation). First, we observe that the model which does not account for model discrepancy
(individual, no $\delta$) does not fit the observed data well, and the prediction uncertainty is quite large. The
other three approaches, which account for model discrepancy, perform similarly in the regions where we have observed
data. While all three models perform well in regions without observed data, the model that shares information about
both the physical parameter $\phi$ and the discrepancy (hierarchical $\delta$) has the smallest uncertainty.

\begin{figure}[ht]
  \centering
  \includegraphics[width=\linewidth]{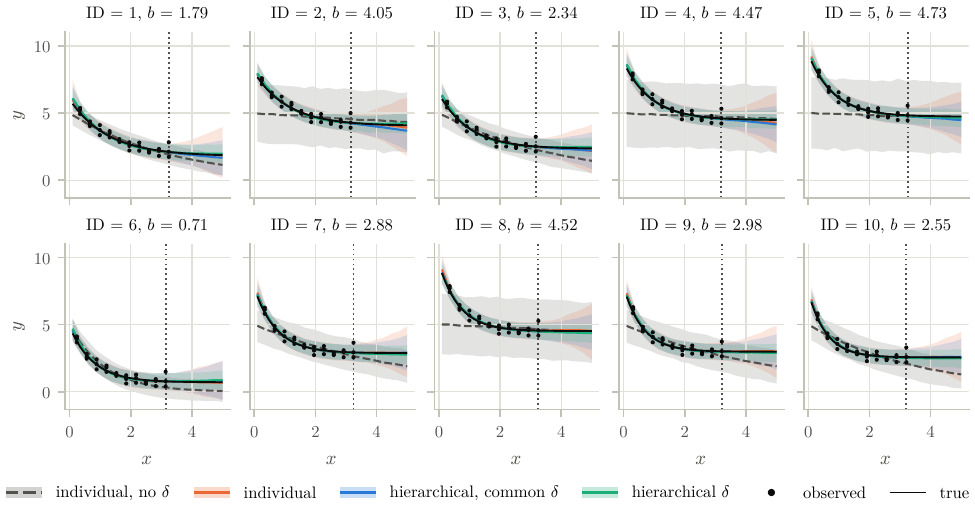}
  \caption{Toy example, predictions: the posterior predictive means (lines) and 95\% prediction intervals (bands) of
  the four models for each individual, together with the observations (dots) and the curve that the data follow
  (black). The panel titles give the offset $b$ of each individual, and the dotted line is the largest observed input
  of each individual, where the extrapolation starts.}
  \label{fig:pred_toy}
\end{figure}

\section{Cardiovascular model (Sections~\ref{sec:WK_sim} and~\ref{sec:WK_real})}\label{app:wk}

\subsection{Physics-informed GP model}

We provide details about the construction of the physics-informed WK prior. The model is formulated as in
Section~\ref{sec:PIP}, \eqref{eq:PI}, as follows
\begin{equation}
  \begin{split}
    \mathbf{y}_P &= P^{\mathrm{WK2}}(\mathbf{t}_P)+\delta(\mathbf{t}_P)+\bm{\varepsilon}_P,\\
    \mathbf{y}_Q &= Q^{\mathrm{WK2}}(\mathbf{t}_Q)+\bm{\varepsilon}_Q,
  \end{split}
\end{equation}
where $P^{\mathrm{WK2}}(t_P)\sim\GP(\mu_P,K(t_P,t_P'))$, $\varepsilon_P\sim N(0,\sigma_P^2)$ and
$\varepsilon_Q\sim N(0,\sigma_Q^2)$. In addition we assume a GP prior for the model discrepancy,
$\delta(t_P)\sim\GP(0,K_\delta(t_P,t_P'))$, resulting in the following multi-output GP prior
\begin{equation}
  p(\mathbf{y}\mid\bm{\theta},\bm{\phi},\sigma_P,\sigma_Q) = \N(\bm{\mu},\mathbf{K}),
\end{equation}
where
\[
  \mathbf{y}=\begin{bmatrix}\mathbf{y}_P\\ \mathbf{y}_Q\end{bmatrix},\qquad
  \bm{\mu}=\begin{bmatrix}\bm{\mu}_P\\ R^{-1}\cdot\bm{\mu}_P\end{bmatrix},
\]
\begin{equation}
  \mathbf{K}=\begin{bmatrix}
    K_{PP}(\mathbf{t}_P,\mathbf{t}_P\mid\bm{\theta})+K_\delta(\mathbf{t}_P,\mathbf{t}_P\mid\bm{\omega})+\sigma_P^2I_P & K_{PQ}(\mathbf{t}_P,\mathbf{t}_Q\mid\bm{\theta},\bm{\phi})\\
    K_{QP}(\mathbf{t}_Q,\mathbf{t}_P\mid\bm{\theta},\bm{\phi}) & K_{QQ}(\mathbf{t}_Q,\mathbf{t}_Q\mid\bm{\theta},\bm{\phi})+\sigma_Q^2I_Q
  \end{bmatrix}
\end{equation}
and
\begin{equation}
  \begin{split}
    K_{PQ}(t,t') &= R^{-1}K_{PP}(t,t')+C\frac{\partial K_{PP}(t,t')}{\partial t'},\\
    K_{QP}(t,t') &= R^{-1}K_{PP}(t,t')+C\frac{\partial K_{PP}(t,t')}{\partial t},\\
    K_{QQ}(t,t') &= R^{-2}K_{PP}(t,t')+C^2\frac{\partial^2K_{PP}(t,t')}{\partial t\,\partial t'}.
  \end{split}
\end{equation}
In $K_{QQ}$ the cross terms $(C/R)\big(\partial_t+\partial_{t'}\big)K_{PP}(t,t')$ cancel, because $K_{PP}$ is
stationary and so $\partial_{t'}K_{PP}=-\partial_tK_{PP}$. The PIGP model which does not account for model
discrepancy is the same, with the difference that the discrepancy kernel $K_\delta$ is removed from the first block of
the covariance matrix $\mathbf{K}$.

\subsection{Priors}\label{app:wk_priors}

In Table~\ref{table:wk_priors} we give the priors of the four WK models. The individual models have their own
parameters for each individual. The hierarchical models share information about the physical parameters, the mean
level $\mu_{\mathrm{WK2}}$ (the mean parameter $\bm{\beta}$ in \eqref{eq:PI}) and the kernel parameters of the
physics-informed prior, while in the model with common discrepancy the discrepancy hyperparameters are common for all
individuals. The log-normal priors are parametrized as in \eqref{eq:prior_rho}, with median $m$ and log-scale spread
$\tau$, and $\bar{y}_P$ denotes the mean of the pressure data of each individual. The rest of the notation is the same
as in Table~\ref{table:toy_priors}.

\begin{table}[ht]
  \centering
  \footnotesize
  \setlength{\tabcolsep}{4pt}
  \begin{tabular}{>{\raggedright\arraybackslash}p{0.12\linewidth}>{\raggedright\arraybackslash}p{0.16\linewidth}>{\raggedright\arraybackslash}p{0.16\linewidth}>{\raggedright\arraybackslash}p{0.22\linewidth}>{\raggedright\arraybackslash}p{0.22\linewidth}}
    \toprule
    parameter & individual, no $\delta$ & individual & hierarchical, common $\delta$ & hierarchical $\delta$\\
    \midrule
    \multicolumn{5}{l}{\emph{Simulation study (Section~\ref{sec:WK_sim})}}\\
    $R_m$, $C_m$ & $U(0.5,3)$ & $U(0.5,3)$ & $\mu+\tau\tilde{\nu}_m$, $\tilde{\nu}_m\sim N^{+}(0,1)$; $\mu\sim U(0.5,2)$, $\tau\sim U(1,2)$ & the same\\
    mean level $\mu_{\mathrm{WK2}}$ & $N(\bar{y}_P,20)$ on $[0,400]$ & $N(\bar{y}_P,20)$ on $[0,400]$ & $\mu+\tau\tilde{\nu}_m$, $\tilde{\nu}_m\sim N^{+}(0,1)$; $\mu\sim U(60,100)$, $\tau$ flat on $[20,\infty)$ & the same\\
    kernel $\rho_{\mathrm{WK2}}$ & $N(0,1/3)$ on $[0.05,\infty)$ & $N(0,1/3)$ on $[0.05,\infty)$ & log-normal: $m\sim\text{IG}(2,2)$, $\tau\sim N^{+}(0,0.5)$ & the same\\
    kernel $\alpha_{\mathrm{WK2}}$ & $N(0,20)$ on $[5,\infty)$ & $N^{+}(0,20)$ & log-normal: $m\sim N^{+}(0,20)$, $\tau\sim N^{+}(0,10)$ & the same\\
    discrepancy $\rho$ & --- & $N^{+}(0,1/3)$ & $\text{IG}(2,0.5)$ on $[0.05,1]$, common & log-normal: $m\sim\text{IG}(2,0.5)$, $\tau\sim N^{+}(0,0.5)$\\
    discrepancy $\alpha$ & --- & $N^{+}(0,20)$ & $N(0,20)$ on $[5,40]$, common & log-normal: $m\sim N^{+}(0,20)$, $\tau\sim N^{+}(0,10)$\\
    $\sigma_P$ & $U(0,20)$ & $U(0,20)$ & $U(0,10)$, shared & $U(0,10)$, shared\\
    $\sigma_Q$ & $U(0,20)$ & $U(0,20)$ & $U(0,20)$, shared & $U(0,20)$, shared\\
    \midrule
    \multicolumn{5}{l}{\emph{Real data (Section~\ref{sec:WK_real}): only the priors that differ}}\\
    $C_m$ & $U(0.5,6)$ & $U(0.5,6)$ & as $R_m$ & as $R_m$\\
    mean level $\mu_{\mathrm{WK2}}$ & $N(\bar{y}_P,10)$ on $[0,\infty)$ & $N(\bar{y}_P,10)$ on $[0,\infty)$ & as above & as above\\
    kernel $\rho_{\mathrm{WK2}}$ & $N^{+}(0,1)$ & $N^{+}(0,1)$ & as above & as above\\
    kernel $\alpha_{\mathrm{WK2}}$ & $N(0,20)$ on $[0,50]$ & $N(0,20)$ on $[0,50]$ & as above & as above\\
    discrepancy $\alpha$ & --- & $N(0,10)$ on $[0,30]$ & as above & as above\\
    $\sigma_P$ & $U(0,40)$ & $U(0,10)$ & $U(0,10)$ for each individual & $U(0,10)$ for each individual\\
    $\sigma_Q$ & $U(0,40)$ & $U(3,40)$ & $U(0,40)$ for each individual & $U(0,40)$ for each individual\\
    \bottomrule
  \end{tabular}
  \caption{Priors of the WK models. All kernels of the simulation study are squared exponential,
  $\alpha^2\exp\!\big(-(t-t')^2/\rho^2\big)$, and those of the real data periodic (Section~\ref{sec:WK_real}).}
  \label{table:wk_priors}
\end{table}

\subsection{Simulation study}

\begin{figure}[ht]
  \centering
  \includegraphics[width=\linewidth]{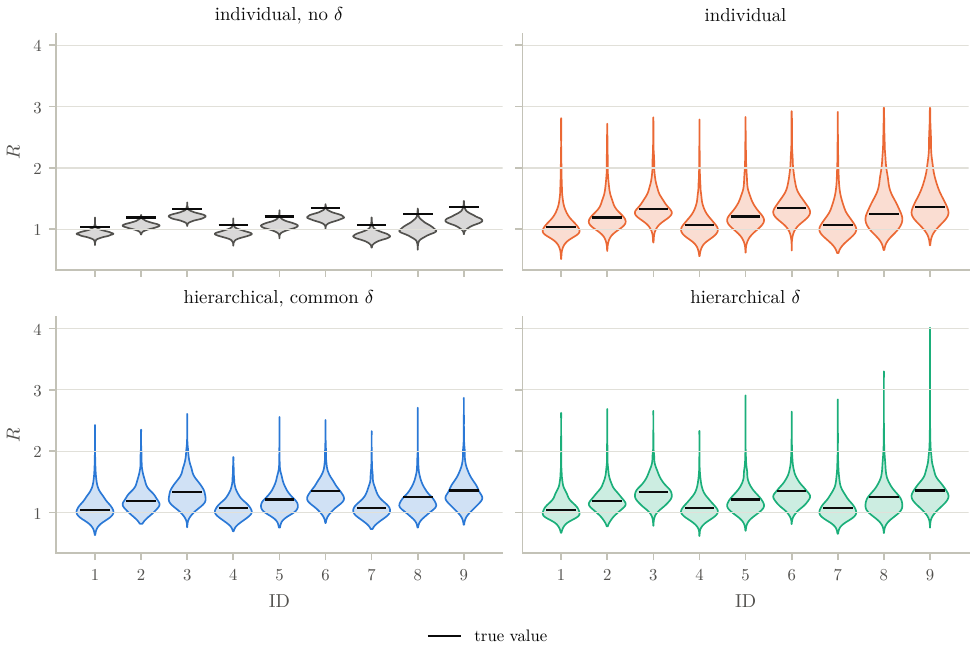}
  \caption{Cardiovascular model: simulation study, posterior distributions of $R$ for each individual and the four
  models. The black lines represent the true values $R_1+R_2$.}
  \label{fig:post_R}
\end{figure}

\begin{figure}[ht]
  \centering
  \includegraphics[width=\linewidth]{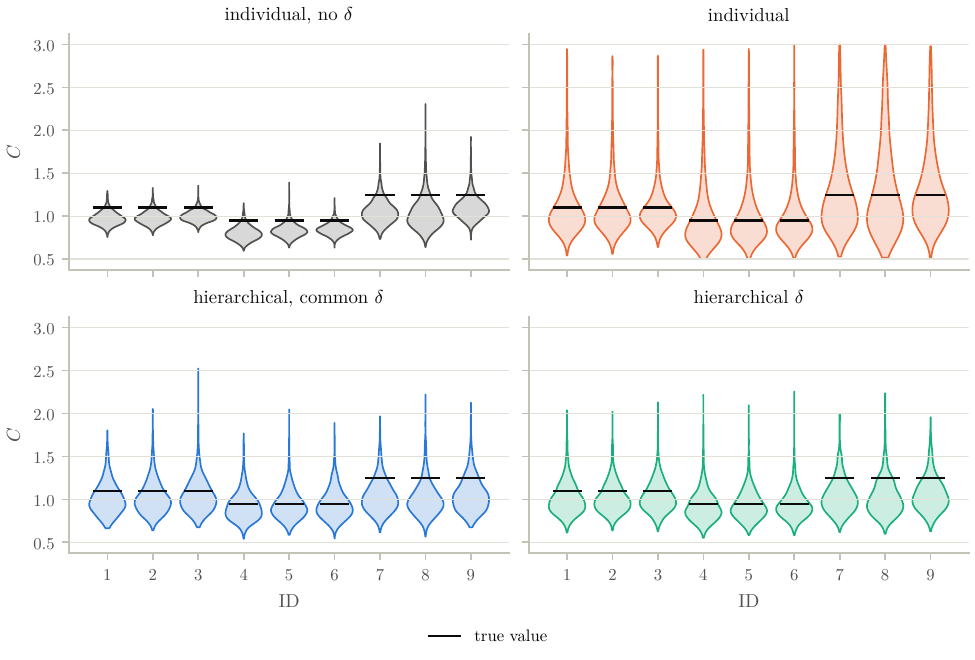}
  \caption{Cardiovascular model: simulation study, posterior distributions of $C$ for each individual and the four
  models. The black lines represent the true values.}
  \label{fig:post_C}
\end{figure}

In Figures~\ref{fig:post_R} and~\ref{fig:post_C}, we plot the posterior distributions for $R$ and $C$ for all four
approaches. In both figures, we observe that for the model without discrepancy (individual, no $\delta$), the
posteriors are over-confident and underestimate both $R$ and $C$. The model which accounts for model discrepancy but
does not share information (individual) produces more reasonable estimates of the physical parameters, though in some
cases it can be too uncertain. For example, in Figure~\ref{fig:post_C} the posterior of $C$ can cover almost the
whole prior range. The models that share information (hierarchical, common $\delta$ and hierarchical $\delta$) have
reduced posterior uncertainty while covering the true values of $R$ and $C$. Furthermore, the posterior densities for
the two models are very similar, suggesting that the more parsimonious model (hierarchical, common $\delta$) is
sufficient.

\begin{figure}[ht]
  \centering
  \includegraphics[width=\linewidth]{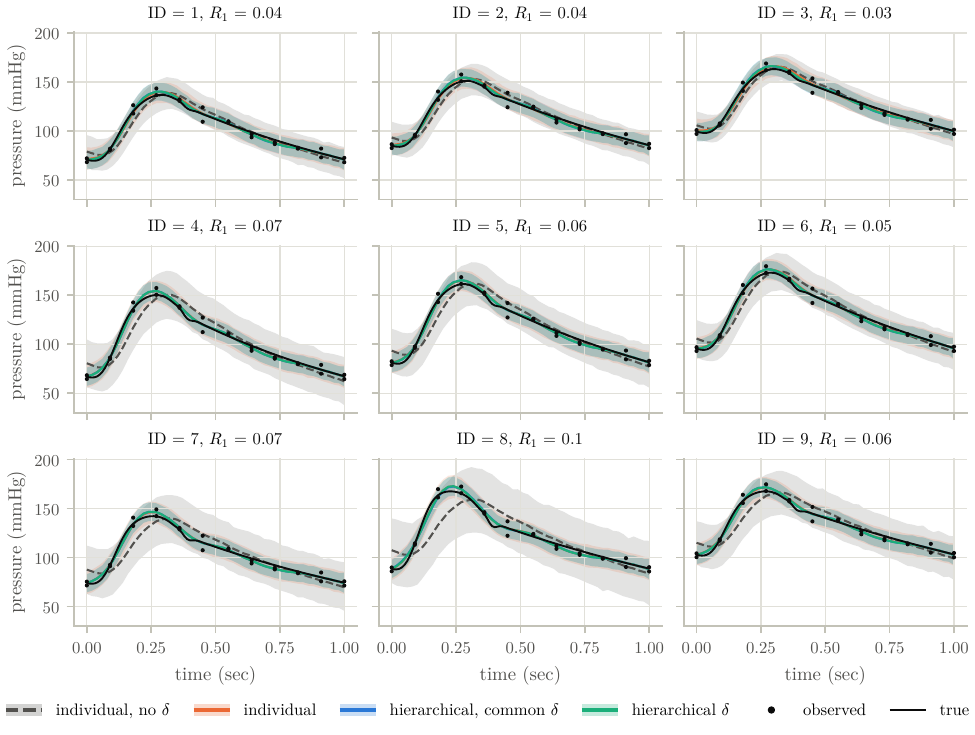}
  \caption{Cardiovascular model: simulation study, pressure predictions. The posterior predictive means (lines) and 95\%
  prediction intervals (bands) of the four models for each individual, together with the observations (dots) and the
  true WK3 pressure (black). The panel titles give the value of $R_1$ for each individual.}
  \label{fig:pred_P}
\end{figure}

\begin{figure}[ht]
  \centering
  \includegraphics[width=\linewidth]{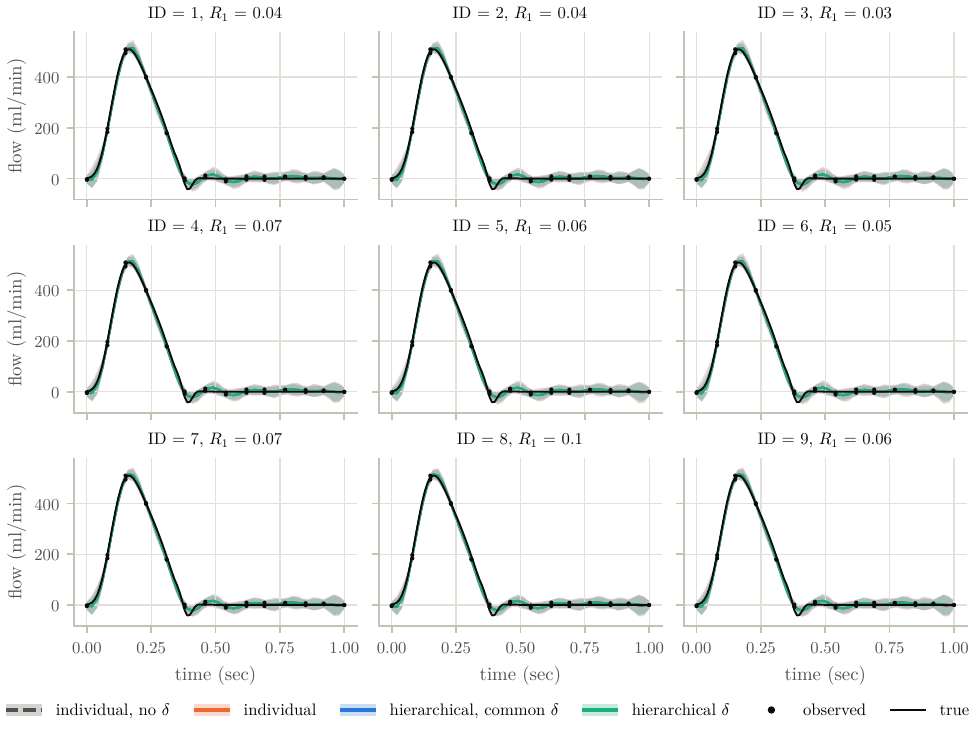}
  \caption{Cardiovascular model: simulation study, flow predictions as in Figure~\ref{fig:pred_P}, with the true flow
  (black).}
  \label{fig:pred_Q}
\end{figure}

In Figures~\ref{fig:pred_P} and~\ref{fig:pred_Q}, the predictions of all four models for the two model outputs
(blood pressure and blood flow) are plotted. The model which does not account for discrepancy produces more uncertain
predictions than the other three models. We see that this uncertainty increases with the values of the parameter
$R_1$, which controls the discrepancy between the two models (WK2 and WK3). Even if the posterior uncertainty for $R$
and $C$ is larger for the model that does not share information (individual), its prediction uncertainty is similar
to that of the two models that share information (hierarchical, common $\delta$ and hierarchical $\delta$). In
Figure~\ref{fig:pred_Q}, the blood flow predictions are plotted. All models perform similarly, but the model that does
not account for discrepancy (individual, no $\delta$) has slightly larger prediction uncertainty.

\subsection{Real case study}

\begin{figure}[ht]
  \centering
  \includegraphics[width=\linewidth]{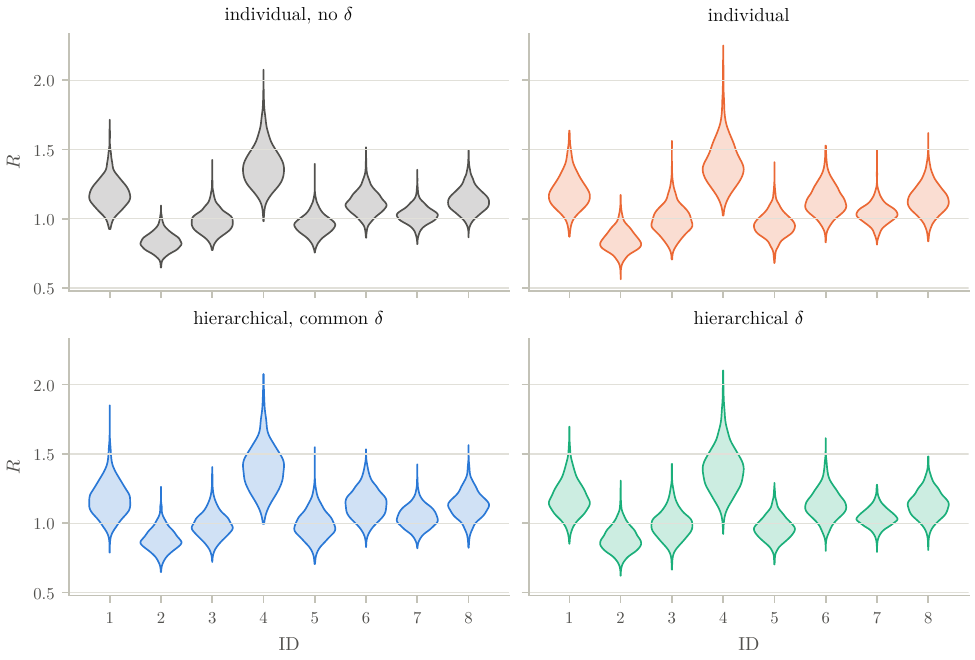}
  \caption{Cardiovascular model: real data, posterior distributions of $R$ for each individual and the four models.}
  \label{fig:post_R_real}
\end{figure}

\begin{figure}[ht]
  \centering
  \includegraphics[width=\linewidth]{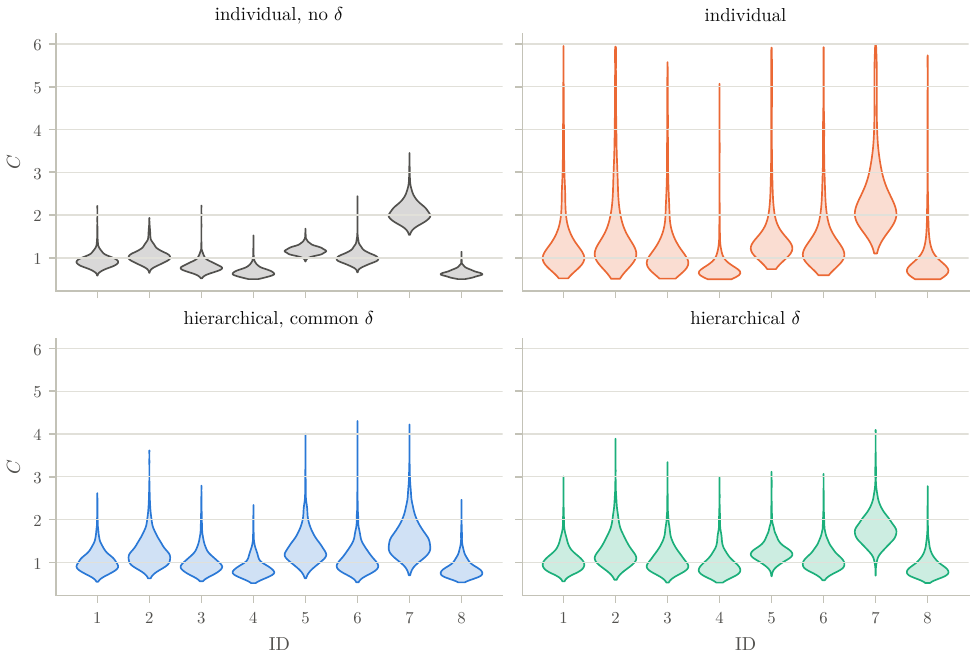}
  \caption{Cardiovascular model: real data, posterior distributions of $C$ for each individual and the four models.}
  \label{fig:post_C_real}
\end{figure}

In Figures~\ref{fig:post_R_real} and~\ref{fig:post_C_real}, the posterior distributions for $R$ and $C$ for all four
approaches are plotted. For the physical parameter $R$, we observe that all four models produce quite similar
posterior distributions, and the posterior variance is reasonable. This is in contrast with the simulation study,
where the model without discrepancy (individual, no $\delta$) was biased and overconfident. For the parameter $C$, the
models that share information (hierarchical, common $\delta$ and hierarchical $\delta$) have reduced the posterior
uncertainty substantially compared to the model that accounts for discrepancy but does not share information
(individual), by about 60\% (Table~\ref{table:reduction}). This aligns with the simulation study, but the reduction in
uncertainty is larger in the real data.

\begin{figure}[ht]
  \centering
  \includegraphics[width=\linewidth]{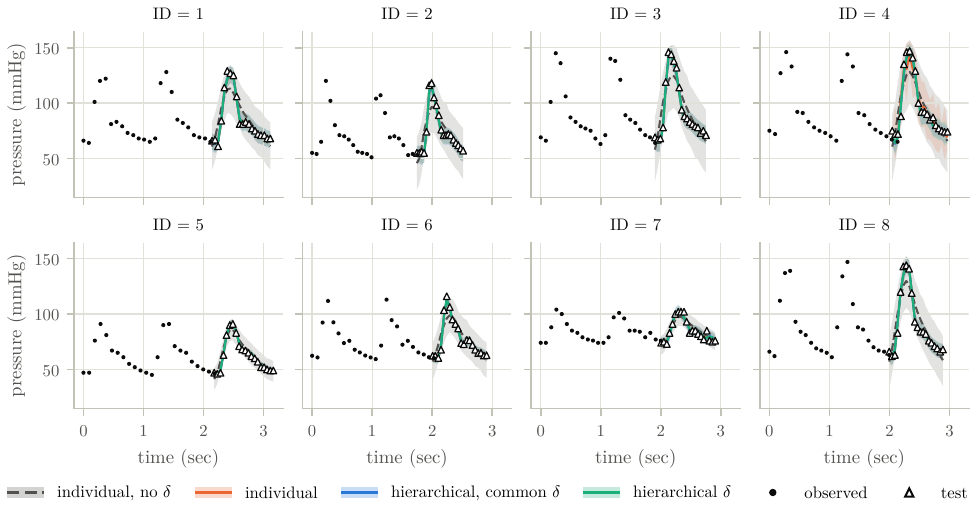}
  \caption{Cardiovascular model: real data, pressure predictions for the held-out third cardiac cycle. The posterior
  predictive means (lines) and 95\% prediction intervals (bands) of the four models, together with the observations of
  the first two cycles (dots) and the held-out observations (triangles).}
  \label{fig:pred_P_real}
\end{figure}

For each individual, there are observations from two cardiac cycles. Each cardiac cycle is the time between two
consecutive heartbeats, and it is repeated with some physical variability. Hence, the periodic kernel is a natural
choice for the physics-informed prior. Another periodic kernel is also used for the GP prior on the discrepancy. In
Figure~\ref{fig:pred_P_real}, the predictions for all eight individuals for all four different models are plotted.
Predictions are similar to the simulation study, where we observe that the model that does not account for model
discrepancy has quite large prediction uncertainty. In Table~\ref{table:rmse}, we also see that the model that shares
information between individual discrepancies (hierarchical $\delta$) has the lowest RMSE, CRPS and NLPD for pressure,
while Table~\ref{table:flow} gives the scores for flow.

\begin{table}[ht]
  \centering
  \small
  \begin{tabular}{llcccc}
    \toprule
    case study & score & \shortstack{individual,\\no $\delta$} & individual & \shortstack{hierarchical,\\common $\delta$} & \shortstack{hierarchical\\$\delta$}\\
    \midrule
    WK simulation & RMSE & 9.58 & \textbf{9.42} & 9.47 & 9.48 \\
     & CRPS & 7.98 & \textbf{7.92} & 8.03 & 8.04 \\
     & NLPD & \textbf{4.14} & \textbf{4.14} & 4.28 & 4.28 \\
     & 50\% PI coverage & 0.40 & 0.40 & 0.36 & 0.36 \\
     & 95\% PI coverage & 0.89 & 0.88 & 0.82 & 0.82 \\
    \midrule
    WK real data & RMSE & 24.90 & 24.26 & 24.20 & \textbf{24.19} \\
     & CRPS & 13.60 & 13.30 & \textbf{13.27} & 13.28 \\
     & NLPD & 4.69 & 4.67 & \textbf{4.66} & 4.67 \\
     & 50\% PI coverage & 0.78 & 0.76 & 0.76 & 0.76 \\
     & 95\% PI coverage & 0.96 & 0.94 & 0.94 & 0.94 \\
    \bottomrule
  \end{tabular}
  \caption{Prediction scores for flow, as in Table~\ref{table:rmse} for pressure.}
  \label{table:flow}
\end{table}

\section{Larger-scale experiment}\label{app:large}

We now consider a larger-scale experiment by increasing the number of individuals to $M=100$. We use the toy model
again in a similar setup as described in Section~\ref{sec:toy}. The true individual parameter values $\phi_m$,
$m=1,\ldots,100$, are equally spaced from 0.8 to 1.7, and the individual offsets $b_m$ are sampled randomly from a
uniform distribution on the interval $[0.5,5]$. As in Section~\ref{sec:toy}, individual $m$ is observed at the inputs
$x_j+d_m$ with $d_m\sim U(0.1,0.25)$, so its discrepancy is $(a_m-5)\cdot\exp(-\phi_m\cdot x)+b_m$ with $a_m$ between
3.86 and 5.13, and one noise vector is added to the data of every individual.

As in Section~\ref{sec:toy}, we fit the four models of Table~\ref{table:models}, with the priors of
Appendix~\ref{app:toy_priors}. The two models that are fitted to each individual separately use three chains of
4,000 iterations, with \texttt{adapt\_delta} 0.99 for the model with discrepancy and 0.95 for the model without, and
the two hierarchical models three chains of 2,000 iterations, in every case with half of the iterations as warm-up.
The convergence diagnostics are reported in Appendix~\ref{app:diagnostics}, together with the reason why the model
with discrepancy needs the higher target acceptance rate. To summarize
the results for the 100 individuals, we study the coverage of the posterior distributions, that is, the proportion of
the posterior 95\% credible intervals that cover the true physical parameter values. We are mainly interested in the
degree of uncertainty about the physical parameter, which can be expressed by the length of the 95\% credible
intervals, and we also study the reduction of uncertainty of the proposed approach compared to the model that accounts
for model discrepancy but does not share information between individuals.

\begin{figure}[ht]
  \centering
  \includegraphics[width=\linewidth]{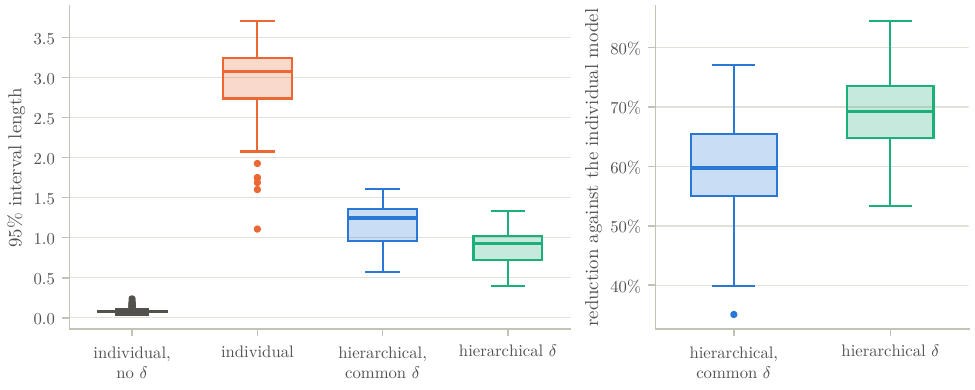}
  \caption{Large-scale experiment with 100 individuals. The left plot presents the boxplots of 95\% credible interval
  lengths for the four models. The coverage of the model that does not account for discrepancy (individual, no
  $\delta$) is 0\%, while for the other three models, which account for model discrepancy, it is 100\%. The right plot
  presents the reduction in posterior uncertainty for the two models that share information between individuals,
  compared to the model that accounts for discrepancy but does not share information between individuals. The model
  with common discrepancy (hierarchical, common $\delta$) reduces the individual 95\% interval widths on average by
  60\% (from 35\% to 77\% across individuals), while the model with hierarchical discrepancy (hierarchical $\delta$)
  reduces it on average by 70\% (from 53\% to 85\%).}
  \label{fig:large_scale}
\end{figure}

In the left plot of Figure~\ref{fig:large_scale}, the boxplots of the lengths of the 95\% credible intervals for the
four models are presented. The model that does not account for model discrepancy (individual, no $\delta$) has the
smallest uncertainty across all individuals, though its coverage is 0\%. The other three models, which account for
model discrepancy, have 100\% coverage. The model that does not share information between individuals (individual)
has large posterior uncertainty for most individuals, and therefore, even if it covers the true value, it can be quite
impractical. The two models that share information between individuals (hierarchical, common $\delta$ and
hierarchical $\delta$) have reduced the uncertainty substantially while covering the true value for every individual.
The right plot of Figure~\ref{fig:large_scale} presents the reductions of uncertainty for all individuals for the two
models that share information between individuals, compared to the model that accounts for discrepancy but does not
share information. The model with common discrepancy (hierarchical, common $\delta$) reduces the individual 95\%
interval widths on average by 60\%, and by 35\% to 77\% for single individuals, while the model with hierarchical
discrepancy (hierarchical $\delta$) reduces it on average by 70\%, and by 53\% to 85\%.

\section{MCMC diagnostics}\label{app:diagnostics}

In Table~\ref{table:diagnostics} we report, for each case study and model, the number of divergent transitions, the
largest rank-normalized $\Rhat$ and the smallest bulk and tail effective sample sizes \cite{vehtari2021rank}, over all
the parameters of the model and, for the individual models, over all the fits.

\begin{table}[ht]
  \centering
  \footnotesize
  \setlength{\tabcolsep}{3pt}
  \begin{tabular}{llrrrrr}
    \toprule
    case study & model & fits & divergent & max $\Rhat$ & \multicolumn{2}{c}{min ESS}\\
    \cmidrule(lr){6-7}
     & & & transitions & & bulk & tail\\
    \midrule
    Toy example (Section~\ref{sec:toy}) & individual, no $\delta$ & 10 & 0 & 1.006 & 858 & 709\\
     & individual & 10 & 3 & 1.007 & 894 & 474\\
     & hierarchical, common $\delta$ & 1 & 0 & 1.003 & 1585 & 1039\\
     & hierarchical $\delta$ & 1 & 0 & 1.004 & 1037 & 952\\
    \midrule
    Toy example, predictions (Appendix~\ref{app:toy}) & individual, no $\delta$ & 10 & 0 & 1.006 & 930 & 700\\
     & individual & 10 & 3 & 1.006 & 617 & 353\\
     & hierarchical, common $\delta$ & 1 & 0 & 1.003 & 1090 & 1297\\
     & hierarchical $\delta$ & 1 & 0 & 1.006 & 1021 & 1249\\
    \midrule
    WK simulation (Section~\ref{sec:WK_sim}) & individual, no $\delta$ & 9 & 0 & 1.006 & 1718 & 1051\\
     & individual & 9 & 0 & 1.006 & 723 & 606\\
     & hierarchical, common $\delta$ & 1 & 0 & 1.012 & 305 & 318\\
     & hierarchical $\delta$ & 1 & 0 & 1.011 & 304 & 309\\
    \midrule
    WK real data (Section~\ref{sec:WK_real}) & individual, no $\delta$ & 8 & 0 & 1.014 & 518 & 480\\
     & individual & 8 & 0 & 1.014 & 319 & 196\\
     & hierarchical, common $\delta$ & 1 & 0 & 1.010 & 263 & 311\\
     & hierarchical $\delta$ & 1 & 0 & 1.014 & 234 & 311\\
    \midrule
    100 individuals (Appendix~\ref{app:large}) & individual, no $\delta$ & 100 & 0 & 1.006 & 1313 & 1177\\
     & individual & 100 & 1 & 1.006 & 1299 & 781\\
     & hierarchical, common $\delta$ & 1 & 0 & 1.008 & 755 & 925\\
     & hierarchical $\delta$ & 1 & 0 & 1.009 & 563 & 589\\
    \bottomrule
  \end{tabular}
  \caption{Convergence diagnostics of every fit of the case studies. The individual models are fitted once per
  individual, so their rows summarize all the fits of that case study. The toy example is fitted with three chains of
  2,000 iterations and the other case studies with three chains of 1,000 iterations, in both cases with half of them
  warm-up, except for the experiment with 100 individuals, whose settings are given in
  Appendix~\ref{app:large}. The individual fits of the toy example therefore have 3,000 draws, those of the
  cardiovascular studies 1,500, and those of the experiment with 100 individuals 6,000 and 3,000.}
  \label{table:diagnostics}
\end{table}

We aim at $\Rhat\le1.01$, an effective sample size of at least 400 and no divergent transitions. All fits have
$\Rhat\le1.014$ and at most three divergent transitions, and the smallest effective sample size is 196 out of 1,500
draws, for the individual model of the real data. Two settings differ from Stan's defaults. In the simulation study
the model without discrepancy and the hierarchical models use \texttt{adapt\_delta} 0.95, since the posterior of
$\rho_{\mathrm{WK2}}$ of the model without discrepancy is bimodal for individual 8, and with this setting all chains
stay in the same mode. In the experiment with 100 individuals the individual model with discrepancy uses
\texttt{adapt\_delta} 0.99, since for small offsets $b_m$ the discrepancy amplitude $\alpha$ approaches zero, where
$\rho$ is not identified, and the resulting funnel produces divergent transitions at the default setting. The
diagnostics of the toy example, the real case study and the experiment with 100 individuals come from refits with the
same models, data, seeds and settings as the saved posterior draws.

\section{Amortized inference: details (Sections~\ref{sec:amortized} and~\ref{sec:scalability})}\label{app:amortized}

\subsection{Priors}\label{app:amortized_priors}

In Table~\ref{table:amortized_priors} we compare the priors of the amortized model with those of the hierarchical
$\delta$ WK model of Section~\ref{sec:WK_sim}, where $N^+(0,s)$ denotes the half-normal distribution with scale $s$.
The stage-1 prior $p_1$ has the same priors for $\bm{\theta}_m$, $\bm{\beta}_m$ and the noise levels. For $\rho_m$ and
$\alpha_m$ it uses the half-normal priors $N^+(0,1/3)$ and $N^+(0,20)$ of the individual model, and for $R$ and $C$
the prior $U(0.5,6)$.

\begin{table}[ht]
  \centering
  \small
  \begin{tabular}{>{\raggedright\arraybackslash}p{0.16\linewidth}>{\raggedright\arraybackslash}p{0.4\linewidth}>{\raggedright\arraybackslash}p{0.34\linewidth}}
    \toprule
    & amortized model (Section~\ref{sec:scalability}) & hierarchical $\delta$ (Section~\ref{sec:WK_sim})\\
    \midrule
    $R_m$, $C_m$ & $\mu+\tau\tilde{\nu}_m$, $\tilde{\nu}_m\sim N^+(0,1)$, $\mu\sim U(0.5,2)$, $\tau\sim U(1,2)$ & the same\\
    discrepancy $\rho_m$ & $\log\rho_m\sim N(\log m_\rho,\tau_\rho^2)$, $\log m_\rho\sim N(\log0.2,1)$, $\tau_\rho\sim N^+(0,0.5)$ & log-normal, $m_\rho\sim\text{Inv-Gamma}(2,0.5)$, $\tau_\rho\sim N^+(0,0.5)$\\
    discrepancy $\alpha_m$ & $\log\alpha_m\sim N(\log m_\alpha,\tau_\alpha^2)$, $\log m_\alpha\sim N(\log10,1)$, $\tau_\alpha\sim N^+(0,0.5)$ & log-normal, $m_\alpha\sim N^+(0,20)$, $\tau_\alpha\sim N^+(0,10)$\\
    kernel $\bm{\theta}_m$ & not pooled: length scale $N^+(0,1/3)$ above 0.05, marginal sd $N^+(0,20)$ & log-normal, pooled\\
    mean level $\bm{\beta}_m$ & not pooled: $N(110,30^2)$ & pooled: $\mu_\beta+\tau_\beta\tilde{\nu}_m$, $\mu_\beta\in[60,100]$, $\tau_\beta\ge20$\\
    noise & $\sigma_{P,m},\sigma_{Q,m}\sim U(0,20)$ for each individual & $\sigma_P\sim U(0,10)$, $\sigma_Q\sim U(0,20)$, shared\\
    \bottomrule
  \end{tabular}
  \caption{Priors of the amortized model and of the hierarchical $\delta$ WK model.}
  \label{table:amortized_priors}
\end{table}

\subsection{Settings}\label{app:amortized_settings}

\paragraph{Data}
For each individual we have 12 pressure and 14 flow observations per cycle over two cycles, with the inflow of
Section~\ref{sec:WK_sim}. The parameters are drawn independently for each individual, where $R_2\sim U(1,1.3)$,
$C\sim U(0.95,1.25)$ and $R_1\sim U(0.02,0.1)$, and the noise is also drawn for each individual, $N(0,4^2)$ for
pressure and $N(0,10^2)$ for flow. The population of 15 individuals consists of the first 15 individuals of the
population of 50. The best-fitting WK2 parameters of an individual are the parameters of the WK2 fit to its
noise-free WK3 pressure.

\paragraph{Flow}
We use a neural spline flow with 6 transforms and two hidden layers of 256 units, conditioned on a 64-dimensional
embedding of the data that is computed by a multilayer perceptron. The input of the embedding is the replicate means
and half-differences of pressure and flow, and the log root mean square of the half-differences, which carries the
information about the noise levels. The flow was trained for 30 epochs of $10^6$ new simulations each, in 11.3
minutes, and the remaining settings are given in the code.

\paragraph{Stage 1}
In the first round we use $2\times10^4$ proposals and 5,000 resampled draws for each individual, with up to two
rounds of adaptive importance sampling, where the Student-$t$ proposal has 5 degrees of freedom and is mixed with 30\%
flow draws. In the focused rounds we use $5\times10^4$ proposals ($2\times10^4$ for $M=500$) and up to three rounds.

\paragraph{Stage 2}
We run four chains of adaptive random-walk Metropolis on unbounded coordinates, that is, $\mu$ and $\tau$ of $R$ and
$C$ on the logit scale of their intervals, and the population means and log spreads of $\rho$ and $\alpha$. After
5,000 warm-up iterations, blocks of iterations are added until $\Rhat\le1.01$ and the bulk and tail ESS are at least
400.

\paragraph{Focusing}
After each stage 2, the stage-1 prior of $\log\rho_m$ and $\log\alpha_m$ is replaced by a normal prior $p_1'$, which is
centred on the posterior mean of their population mean, with a standard deviation equal to twice the 97.5\% quantile
of their population spread. Then stage 1 is run again under $p_1'$, where the proposal is a Student-$t$ distribution
fitted to the previous draws and mixed with the flow, and stage 2 is run again with $p_1'$ in place of $p_1$ in
\eqref{eq:marginal}.

\paragraph{NUTS}
We use CmdStan 2.32.2 with four chains of 1,000 warm-up and 1,000 sampling iterations, and \texttt{adapt\_delta}
0.95. The population prior of $R$ and $C$ is non-centered, as in the models of Section~\ref{sec:experiments}. The
chains ran in parallel on four cores of an Intel Xeon E5-2680~v3 (2.5~GHz), at the same time as the amortized fits.
For $M=15$ and 50 there were no divergent transitions, $\Rhat\le1.008$ and the bulk ESS was at least 561.

\paragraph{Software}
We used Python 3.12, PyTorch 2.14, zuko 1.6.0 and CmdStanPy 1.3.0, on an NVIDIA RTX~3090.

\subsection{Checks before the fits}\label{app:amortized_checks}

Before the fits we checked the implementation in three ways. First, the log density of $p_1$ in PyTorch equals that
of the Stan model up to a constant, with differences below $3\times10^{-10}$, and the stage-2 density equals a direct
computation with SciPy, with differences below $10^{-14}$. Second, without data the NUTS reference reproduces the
population prior, and on stage-1 draws from the stage-1 prior, stage 2 recovers the analytic posterior of $\mu$ and
$\tau$ of $R$ and $C$, with quantiles within 0.03. Third, on 300 data sets simulated from $p_1$ and the WK2 model, the
50\%, 80\% and 95\% intervals after importance sampling covered the true $R$ in 47\%, 82\% and 94.7\% of the data sets
and the true $C$ in 48\%, 77\% and 95.0\%, with a median $\hat{k}$ of 0.21 and no $\hat{k}$ above 0.7.

\subsection{Results in detail}\label{app:amortized_results}

In Table~\ref{table:agreement} we give the agreement with NUTS for each individual, in Table~\ref{table:coverage}
the coverage of the physical values, and in Table~\ref{table:times} the times and the diagnostics.

\begin{table}[ht]
  \centering
  \small
  \setlength{\tabcolsep}{4pt}
  \begin{tabular}{llccccc}
    \toprule
    $M$ & comparison & parameter & shift, median & shift, max & width ratio, median & width ratio, range\\
    \midrule
    15 & final & $R$ & 0.027 & 0.175 & 0.985 & 0.895--1.077\\
     & & $C$ & 0.040 & 0.149 & 1.003 & 0.906--1.066\\
     & & $\rho$ & 0.037 & 0.083 & 1.001 & 0.973--1.051\\
     & & $\alpha$ & 0.059 & 0.134 & 0.985 & 0.968--1.026\\
    \midrule
    50 & final & $R$ & 0.056 & 0.140 & 1.010 & 0.856--1.179\\
     & & $C$ & 0.046 & 0.185 & 1.001 & 0.897--1.208\\
     & & $\rho$ & 0.071 & 0.135 & 1.002 & 0.904--1.110\\
     & & $\alpha$ & 0.049 & 0.156 & 0.996 & 0.873--1.053\\
    \midrule
    15 & before focusing & $R$ & 0.067 & 0.249 & 1.013 & 0.657--1.274\\
     & & $C$ & 0.061 & 0.418 & 1.001 & 0.790--1.167\\
     & & $\rho$ & 0.303 & 0.542 & 1.029 & 0.912--1.092\\
     & & $\alpha$ & 0.289 & 0.473 & 1.075 & 0.992--1.193\\
    \midrule
    50 & before focusing & $R$ & 0.070 & 0.528 & 0.995 & 0.718--1.185\\
     & & $C$ & 0.083 & 0.521 & 0.985 & 0.639--1.296\\
     & & $\rho$ & 0.256 & 0.896 & 1.642 & 1.376--2.178\\
     & & $\alpha$ & 0.189 & 0.960 & 1.186 & 1.034--1.609\\
    \bottomrule
  \end{tabular}
  \caption{Agreement with NUTS for each individual: the absolute difference of the posterior medians in NUTS standard
  deviations, and the ratio of the 95\% widths, amortized over NUTS. ``Before focusing'' is stage 2 on the first
  stage-1 draws. As a benchmark for Monte Carlo error, the two halves of the NUTS run (chains 1--2 against chains
  3--4, 2,000 draws each) differ by at most 0.08 sd in the medians, and their width ratios are 0.84--1.16.}
  \label{table:agreement}
\end{table}

\begin{table}[ht]
  \centering
  \small
  \begin{tabular}{llcccccc}
    \toprule
    $M$ & fit & $R$: 50\% & $R$: 95\% & $R$: width & $C$: 50\% & $C$: 95\% & $C$: width\\
    \midrule
    15  & amortized     & 1.00 & 1.00 & 0.93 & 1.00 & 1.00 & 1.23\\
        & NUTS          & 1.00 & 1.00 & 0.94 & 1.00 & 1.00 & 1.23\\
        & stage 1 alone & 0.93 & 1.00 & 2.22 & 0.87 & 1.00 & 2.81\\
    \midrule
    50  & amortized     & 1.00 & 1.00 & 0.81 & 1.00 & 1.00 & 1.14\\
        & NUTS          & 1.00 & 1.00 & 0.80 & 1.00 & 1.00 & 1.13\\
        & stage 1 alone & 0.98 & 1.00 & 2.31 & 0.90 & 1.00 & 2.91\\
    \midrule
    500 & amortized     & 0.95 & 1.00 & 0.77 & 0.97 & 1.00 & 1.10\\
        & stage 1 alone & 0.98 & 1.00 & 2.20 & 0.85 & 1.00 & 2.90\\
    \bottomrule
  \end{tabular}
  \caption{Coverage of the physical values $R_1+R_2$ and $C$: the share of individuals whose 50\% and 95\% intervals
  contain them, and the mean 95\% width. ``Stage 1 alone'' is each individual under $p_1$, without pooling; its range of
  $R$ and $C$ is $(0.5,6)$, so its widths are not those of the individual model, whose range is $(0.5,3)$. Against the
  best-fitting WK2 parameters, the amortized 95\% intervals contain every individual's value at every $M$, and the 50\%
  intervals contain it for 95--100\% of the individuals for $R$ and 73--88\% for $C$.}
  \label{table:coverage}
\end{table}

\begin{table}[ht]
  \centering
  \footnotesize
  \setlength{\tabcolsep}{3pt}
  \begin{tabular}{lccccc}
    \toprule
    $M$ & stage 1 (min) & stage 2 (min) & amortized total (min) & NUTS (min) & population mass above 6\\
    \midrule
    15  & 0.5 & 6.4  & 6.8  & 37.4    & $5.3\times10^{-3}$\\
    50  & 2.0 & 12.0 & 14.0 & 161.4   & $5.3\times10^{-5}$\\
    500 & 8.7 & 9.2  & 17.9 & not run & $4.8\times10^{-7}$\\
    \bottomrule
  \end{tabular}

  \medskip
  \resizebox{\linewidth}{!}{%
  \begin{tabular}{lccccc}
    \toprule
    $M$ & $\hat{k}$, median / max & flow alone enough & final $\Rhat$, max & final ESS, min & stage-1 draws per individual, median / min\\
    \midrule
    15  & 0.38 / 0.70 & 5 of 15    & 1.001 & 1,196 & 631 / 291\\
    50  & 0.38 / 0.69 & 15 of 50   & 1.007 & 406   & 397 / 114\\
    500 & 0.37 / 0.70 & 124 of 500 & 1.004 & 1,230 & 525 / 132\\
    \bottomrule
  \end{tabular}}
  \caption{Times and diagnostics. The flow was trained once, in 11.3 minutes. ``Population mass above 6'' is the
  largest mass the population prior puts above the upper end of $p_1$, over the posterior draws of $\bm{\psi}$.
  ``Flow alone enough'' counts the individuals whose $\hat{k}$ was at most 0.7 without adaptive importance sampling.
  ``Stage-1 draws per individual'' is the effective number of stage-1 draws behind each individual in the final
  stage~2.}
  \label{table:times}
\end{table}

\paragraph{Stage 1}
For most of the WK3 individuals the flow alone was not enough, since its $\hat{k}$ was above 0.7 for two thirds to
three quarters of them. However, adaptive importance sampling reduced $\hat{k}$ below 0.7 for all of them, and no
individual needed NUTS. There are two reasons that the flow is a poorer proposal here. The first is the mismatch
between WK3 and WK2, since on data simulated from the WK2 model itself the flow alone was enough for every data set
(Appendix~\ref{app:amortized_checks}). The second is the wider range of $p_1$, since on the same 50 WK3 individuals a
flow trained with $R$ and $C$ on $(0.5,3)$ needed adaptation for 12 of them, compared to 35 here. In both cases the
correction with the exact likelihood keeps the stage-1 draws asymptotically exact, at the cost of time. Stage 2
converged in every round, and for every size every round had $\Rhat\le1.01$ and an ESS of at least 400.

\paragraph{Truncation of $p_1$ at 6}
The truncation of $p_1$ at 6 has no visible effect. NUTS, which has no upper limit, never drew $R$ above 3.7 or $C$
above 4.7, and the population mass above 6 was at most 0.5\%. Without pooling, the posteriors of $C$ of some
individuals reach above 5, with up to 12\% of their stage-1 draws there, but the population prior gives little weight
to these draws.

\subsection{Monte Carlo error}\label{app:amortized_mc}

We ran the amortized fit two more times with different seeds, with the same data, flow and settings. For $M=15$ and
50, the medians of $R$ and $C$ of single individuals differ from NUTS by at most 0.20 NUTS standard deviations over
the three runs, and their widths are 0.79 to 1.21 times those of NUTS, which is mostly Monte Carlo error, since the
estimated bias is below 0.02 standard deviations (Table~\ref{table:mc}). The exception is one run for $M=50$, which
placed the population means of $\log\rho$ and $\log\alpha$ 0.60 and 0.42 standard deviations below NUTS, a shift that
the $\Rhat$ and the ESS of stage 2 did not detect, since they assess the stage-2 chains given the stage-1 draws. For
$M=500$, where there is no NUTS reference, the two further runs agree on the population parameters within 0.17
posterior standard deviations, and the typical individual differs by 0.07 standard deviations, but single individuals
by up to 0.54 (Table~\ref{table:two_runs}).

\begin{table}[ht]
  \centering
  \small
  \begin{tabular}{llcccc}
    \toprule
    parameters & $M$ & quantity & amortized error sd & NUTS error sd & bias rms\\
    \midrule
    $R$, $C$ & 15 & medians & 0.046 & 0.015 & 0.000\\
             &    & widths  & 0.042 & 0.029 & 0.019\\
             & 50 & medians & 0.058 & 0.015 & 0.019\\
             &    & widths  & 0.057 & 0.030 & 0.000\\
    \midrule
    $\rho$, $\alpha$ & 15 & medians & 0.070 & 0.019 & 0.000\\
                     &    & widths  & 0.032 & 0.026 & 0.000\\
                     & 50 & medians & 0.225 & 0.014 & 0.031\\
                     &    & widths  & 0.051 & 0.026 & 0.019\\
    \bottomrule
  \end{tabular}
  \caption{Monte Carlo error and bias of the amortized fit, in NUTS standard deviations for the medians and on the log
  scale for the 95\% widths (0.05 is about 5\%). Each group pools its two parameters.}
  \label{table:mc}
\end{table}

\begin{table}[ht]
  \centering
  \footnotesize
  \setlength{\tabcolsep}{3pt}
  \begin{tabular}{lccccc}
    \toprule
    $M$ & population, largest & $R$: shift, median / max & $R$: width ratio & $C$: shift, median / max & $C$: width ratio\\
    \midrule
    15  & 0.12 & 0.06 / 0.09 & 0.89--1.05 & 0.04 / 0.14 & 0.90--1.14\\
    50  & 0.53 & 0.06 / 0.24 & 0.79--1.21 & 0.07 / 0.22 & 0.84--1.15\\
    500 & 0.17 & 0.07 / 0.54 & 0.74--1.46 & 0.07 / 0.36 & 0.72--1.41\\
    \bottomrule
  \end{tabular}
  \caption{The two further amortized runs against each other. ``Population, largest'' is the largest difference
  of a population parameter's posterior median, in the average posterior standard deviation of the two runs. The
  shifts are the differences of each individual's posterior medians, in standard deviations estimated as the 95\% width
  over 3.92. The width ratios give the range over the individuals.}
  \label{table:two_runs}
\end{table}

\subsection{HMC for the models of Section~\ref{sec:WK_sim} at up to 50 individuals}\label{app:hmc_scaling}

We fitted the two hierarchical models of Section~\ref{sec:WK_sim} with NUTS to simulated WK3 populations of 9, 25
and 50 individuals. The populations are drawn from the parameter ranges of Section~\ref{sec:WK_sim}, with their own
noise for each individual, and the populations of 9 and 25 individuals are the first individuals of the population of
50. We run three chains in parallel with 500 warm-up and 500 sampling iterations, as in
Section~\ref{sec:experiments}, but with \texttt{adapt\_delta} 0.95 and a maximum tree depth of 12 instead of the
default values of Stan, and with initial values drawn within $\pm0.5$ on the unconstrained scale. The results are
given in Table~\ref{table:hmc_scaling}. The time per gradient grows as $M^{1.03}$--$M^{1.05}$ and the wall time as
$M^{1.16}$--$M^{1.21}$, where the warm-up takes about 80\% of the time. The smallest effective sample size per minute
falls from 95 to 12 for the common $\delta$ model and from 133 to 6 for the hierarchical $\delta$ model, while there
were no divergent transitions. In five of the six fits the largest $\Rhat$ is above 1.01 (at most 1.026),
which is the threshold that stage~2 of the amortized fit must meet, and therefore these times underestimate the cost of
runs that meet it. Finally, with the default initialization of Stan, one of three chains for $M=50$ was still in
warm-up after 28 minutes.

\begin{table}[!htb]
  \centering
  \footnotesize
  \setlength{\tabcolsep}{4pt}
  \begin{tabular}{lcccccc}
    \toprule
    model & $M$ & wall (min) & ms/gradient & gradients/iteration & max $\Rhat$ & min ESS/minute\\
    \midrule
    hierarchical, common $\delta$ & 9  & 2.5  & 1.48 & 33 & 1.008 & 95\\
    hierarchical $\delta$         & 9  & 2.3  & 1.53 & 46 & 1.014 & 133\\
    hierarchical, common $\delta$ & 25 & 5.8  & 4.04 & 32 & 1.014 & 32\\
    hierarchical $\delta$         & 25 & 6.6  & 4.35 & 43 & 1.026 & 15\\
    hierarchical, common $\delta$ & 50 & 18.8 & 8.65 & 42 & 1.023 & 12\\
    hierarchical $\delta$         & 50 & 18.6 & 9.31 & 40 & 1.015 & 6\\
    \bottomrule
  \end{tabular}
  \caption{NUTS for the hierarchical models of Section~\ref{sec:WK_sim} as the population grows, on three cores of
  an Intel Xeon E5-2680~v3. ``Min ESS/minute'' is the smallest effective sample size over $R$, $C$ and the
  population parameters, divided by the wall time.}
  \label{table:hmc_scaling}
\end{table}

\section{Sensitivity to the lower bound of the population spread}\label{app:atau}

In all the fits of the article, the posteriors of the population spreads $\tau_\phi$ of the physical parameters
concentrate at their lower bound $a_\tau=1$ (Sections~\ref{sec:prior} and~\ref{sec:scalability}). This value was chosen
so that, for $\tau_\phi=1$, 95\% of the mass of the population prior lies within 1.96 of the lower limit $\mu_\phi$,
which for $\mu_\phi$ close to 1 is close to the upper limit 3 of the priors of the individual models. In this section we
examine how much the results depend on this choice. More specifically, we refit the models with
$\tau_\phi\sim U(a_\tau,2)$ for $a_\tau=0.1$, 0.25 and 0.5 and compare them with $a_\tau=1$, while the data, the other
priors, the sampler settings and the seeds are the same as in the article. For the three case studies of
Sections~\ref{sec:experiments} and~\ref{sec:WK_real}, we refit the two hierarchical models with NUTS. For the
populations of Section~\ref{sec:scalability}, we repeat the reference run of the amortized fit once and then run stage~2 again
on its final stage-1 draws for each value of $a_\tau$, so that the flow and stage~1 are shared. For $a_\tau=1$ the
refits reproduce Table~\ref{table:reduction} and Table~\ref{table:psi} up to Monte Carlo error. None of the NUTS fits
had divergent transitions, and the largest $\Rhat$ was 1.020, which is in line with the fits of
Appendix~\ref{app:diagnostics}.

\begin{table}[ht]
  \centering
  \small
  \begin{tabular}{lccccc}
    \toprule
    & toy example & \multicolumn{2}{c}{WK simulation} & \multicolumn{2}{c}{real data}\\
    \cmidrule(lr){2-2}\cmidrule(lr){3-4}\cmidrule(lr){5-6}
    $a_\tau$ & $\phi$ & $R$ & $C$ & $R$ & $C$\\
    \midrule
    1    & 53 / 70 & 33 / 31 & 51 / 52 & 0 / 1 & 62 / 58\\
    0.5  & 63 / 73 & 41 / 42 & 58 / 59 & 5 / 3 & 68 / 64\\
    0.25 & 69 / 74 & 54 / 53 & 65 / 66 & 10 / 12 & 73 / 67\\
    0.1  & 71 / 75 & 62 / 63 & 73 / 73 & 16 / 16 & 74 / 69\\
    \bottomrule
  \end{tabular}
  \caption{Mean relative reduction (\%) of the 95\% interval widths against the individual model, as in
  Table~\ref{table:reduction}, for the hierarchical models with common $\delta$ / hierarchical $\delta$ and for
  different lower bounds $a_\tau$ of the population spread. The value of the article is $a_\tau=1$.}
  \label{table:atau_reduction}
\end{table}

\begin{table}[ht]
  \centering
  \footnotesize
  \setlength{\tabcolsep}{4pt}
  \begin{tabular}{lccccccc}
    \toprule
    & \multicolumn{2}{c}{toy example} & \multicolumn{4}{c}{WK simulation} & real data\\
    \cmidrule(lr){2-3}\cmidrule(lr){4-7}\cmidrule(lr){8-8}
    $a_\tau$ & $\tau_\phi$ & $\phi$ & $\tau_R$, $\tau_C$ & $R$ & $C$ & $C$, best WK2 fit & $\tau_R$, $\tau_C$\\
    \midrule
    1    & 1.14 & 1.00 / 1.00 & 1.12, 1.10 & 1.00 / 1.00 & 0.67 / 1.00 & 1.00 / 1.00 & 1.12, 1.14\\
    0.5  & 0.66 & 0.80 / 1.00 & 0.59, 0.57 & 1.00 / 1.00 & 0.44 / 1.00 & 0.89 / 1.00 & 0.59, 0.62\\
    0.25 & 0.44 & 0.50 / 1.00 & 0.32, 0.31 & 0.67 / 1.00 & 0.33 / 1.00 & 0.67 / 1.00 & 0.34, 0.40\\
    0.1  & 0.35 & 0.30 / 1.00 & 0.18, 0.15 & 0.44 / 1.00 & 0.33 / 0.67 & 0.22 / 1.00 & 0.24, 0.29\\
    \bottomrule
  \end{tabular}
  \caption{The hierarchical model with common $\delta$ for different $a_\tau$: the posterior medians of the population
  spreads, and the share of individuals whose 50\% / 95\% intervals contain the true values, which are the physical
  values for $\phi$, $R$ and $C$, and the best-fitting WK2 parameters in the last column of the WK simulation. The
  hierarchical $\delta$ model gives similar values, except that for $a_\tau=0.25$ its 95\% intervals of $C$ miss two
  individuals.}
  \label{table:atau_case}
\end{table}

\paragraph{Case studies}
In Table~\ref{table:atau_reduction} we see that every reduction increases as $a_\tau$ decreases, for example from 33\%
to 62\% for $R$ in the WK simulation and from 0\% to 16\% for $R$ in the real data, while the ordering of the models
and of the parameters stays the same. Furthermore, the posteriors of the spreads follow the bound
(Table~\ref{table:atau_case}). In the cardiovascular studies their medians are 1.1 to 2.9 times $a_\tau$, and the
lower end of their 95\% intervals is always within 0.02 of $a_\tau$, and only the toy example starts to identify the
spread, with a median of 0.35 for $a_\tau=0.1$. However, the larger reductions come at a cost. In the WK simulation,
for $a_\tau=0.1$ the 95\% intervals of $C$ miss individuals 7--9 under both models, which are the three individuals with
the largest $C$ (1.25), and their intervals are about $[0.75,1.17]$. The intervals still contain the best-fitting
WK2 parameters of every individual for every $a_\tau$, which for these individuals are 1.05 to 1.14. This can be
explained by the structural bias of WK2. When the intervals become narrow enough, they describe the WK2 parameters
that best fit the data rather than the physical values, and a bound of $a_\tau=1$ keeps them wide enough to contain
both. In the toy example, the 50\% coverage decreases from 1.00 to about the nominal value for $a_\tau=0.25$, while
the 95\% coverage stays at 1.00. In the real data, where the true values are unknown, the individual medians move by
up to 1.1 posterior standard deviations for $a_\tau=0.1$ and by at most 0.4 for $a_\tau=0.5$, compared with
$a_\tau=1$.

\begin{table}[ht]
  \centering
  \footnotesize
  \resizebox{\linewidth}{!}{%
  \begin{tabular}{lcccccc}
    \toprule
    & \multicolumn{2}{c}{mean 95\% width, $M=15$ / 50 / 500} & reduction & 95\% coverage & 50\% coverage
    & stage-1 draws, median (min);\\
    $a_\tau$ & $R$ & $C$ & $R$ / $C$ & $R$ / $C$ & $R$ / $C$ & largest shift with half\\
    \midrule
    alone    & 1.47 / 1.39 / 1.37 & 1.68 / 1.64 / 1.64 & & & & \\
    1        & 0.92 / 0.82 / 0.78 & 1.21 / 1.14 / 1.10 & 43 / 33 & 1.00 / 1.00 & 0.97 / 0.96 & 761 (179); 0.11\\
    0.5      & 0.69 / 0.60 / 0.58 & 0.85 / 0.76 / 0.73 & 58 / 55 & 1.00 / 1.00 & 0.87 / 0.84 & 637 (163); 0.12\\
    0.25     & 0.51 / 0.42 / 0.40 & 0.60 / 0.49 / 0.45 & 71 / 72 & 1.00 / 1.00 & 0.54 / 0.41 & 300 (61); 0.22\\
    0.1$^\dagger$ & 0.35 / 0.25 / 0.21 & 0.43 / 0.28 / 0.22 & 85 / 87 & 0.72 / 0.63 & 0.26 / 0.18 & 113 (18); 1.20\\
    \bottomrule
  \end{tabular}}
  \caption{The amortized fit of Section~\ref{sec:scalability} for different $a_\tau$. ``Alone'' is each individual
  fitted alone with $R$ and $C$ uniform on $(0.5,3)$, as in Figure~\ref{fig:population_size}. The reduction (\%), the
  coverage of the physical values and the effective number of stage-1 draws per individual are given for $M=500$.
  The last column also gives the largest shift of $\mu_R$, $\mu_C$, $\tau_R$ or $\tau_C$, over all $M$, when stage~2 is
  run on half of the stage-1 draws, in posterior standard deviations. $^\dagger$This row is not reliable (see the
  text).}
  \label{table:atau_amortized}
\end{table}

\paragraph{Population size}
The results of Section~\ref{sec:scalability} for different $a_\tau$ are given in Table~\ref{table:atau_amortized}.
First, we observe that the spreads $\tau_R$ and $\tau_C$ stay on their lower bound for every $a_\tau$, also for 500
individuals, where for example the 95\% interval of $\tau_R$ is $[0.100,0.110]$ for $a_\tau=0.1$. Hence, the posterior
concentrates at the bound and not at an interior value as the population grows, which means that the likelihood of the
low-fidelity model with a discrepancy term does not bound the spread from below. This can be understood by observing
that the individual posteriors of $R$ and $C$ are wide and overlap, so that the data cannot tell the individuals apart,
and without a lower bound the model would pool them almost completely. Therefore, $a_\tau$ is an assumption that the
model needs, and its value has to come from knowledge about the variation between individuals. Second, the widths
of the individuals stop decreasing after about 50 individuals for every $a_\tau$ from 0.25 to 1, since from 50 to 500
individuals they change by only 3--8\% in this run (1--2\% for $a_\tau=1$ in seeds 1 and 2 of
Figure~\ref{fig:population_size}), while the level they reach is set by $a_\tau$, for example 0.78, 0.58 and
0.40 for $R$. Third, for $a_\tau\ge0.25$ the 95\% intervals contain the physical values of every individual for every
$M$, but for $a_\tau=0.1$ they miss 10--37\% of the individuals for $M\ge50$, since a half-normal with a spread of
about 0.1 is narrower than the simulated population, which spans 1.02 to 1.40 for $R$.

The row for $a_\tau=0.1$ is not reliable, and we report it only for the direction of the effect. Since $R$ and $C$ are
not focused (Section~\ref{sec:scalability}), a narrow population leaves few effective stage-1 draws, with a
median of 80 per individual for $M=50$ and a minimum of 18 for $M=500$. Furthermore, when stage~2 is run on half of
the stage-1 draws, $\mu_R$ moves by 1.20 posterior standard deviations for $M=500$, which is far more than the
difference between two seeds (Table~\ref{table:two_runs}). For $a_\tau=1$ the same check moves the population
parameters by at most 0.11 standard deviations. Note that the check only needs stage~2, which takes a few minutes,
and therefore it can be used to decide when the stage-1 draws are enough, in particular if $R$ and $C$ are focused for
smaller values of $a_\tau$.

In summary, the reductions of the article are on the conservative side. A smaller bound gives larger reductions,
for example 2 to 11 percentage points more for $a_\tau=0.5$ in the case studies and 15 to 22 more for 500
individuals, while the 95\% intervals still contain the physical values of every individual in every study. For
$a_\tau\le0.25$, however, the intervals start to miss the physical values in the WK simulation, because of the
structural bias of WK2, and for $a_\tau=0.1$ also in the population of Section~\ref{sec:scalability}.

\clearpage

\end{document}